\documentclass[a4paper,11pt]{article}
\usepackage{jheppub} 
\usepackage{lineno}
\usepackage[normalem]{ulem}

\newcommand*\xbar[1]{%
  \hbox{%
    \vbox{%
      \hrule height 0.5pt 
      \kern0.3ex
      \hbox{%
        \kern-0.0em
        \ensuremath{#1}%
        \kern-0.0em
      }%
    }%
  }%
} 

\arxivnumber{} 

\title{\boldmath Asymptotic structure of Galilean AdS$_3$ gravity}

\author[a,b]{Luis Avilés,}
\author[a,b,c]{Oscar Fuentealba,}
\author[d]{Diego Hidalgo}
\author[e]{and Pablo Rodríguez}

\affiliation[a]{Instituto de Ciencias Exactas y Naturales (ICEN), Universidad Arturo Prat,\\ Playa Brava 3256, 1111346 Iquique, Chile}
\affiliation[b]{Facultad de Ciencias, Universidad Arturo Prat,\\ Avenida Arturo Prat Chac\'on 2120, 1110939 Iquique, Chile}
\affiliation[c]{International Solvay Institutes, \\ ULB-Campus Plaine CP231, B-1050 Brussels, Belgium}
\affiliation[d]{Nordita, KTH Royal Institute of Technology and Stockholm University,\\ 
Hannes Alfvéns väg 12, SE-106 91 Stockholm, Sweden}
\affiliation[e]{Departamento de Ciencias Exactas, Universidad de Los Lagos,\\ Av. Fuchslocher 1305, Osorno, Chile}

\emailAdd{luaviles@unap.cl}
\emailAdd{ofuentealba@unap.cl}
\emailAdd{diego.hidalgo@su.se}
\emailAdd{pablo.rodriguez@ulagos.cl}

\abstract{The asymptotic structure of the non-relativistic limit of three-dimensional gravity in the presence of a negative cosmological constant is studied. This theory is formulated through a Chern-Simons action for the doubly extended Newton-Hooke algebra on AdS$_3$. Canonical realization of the asymptotic symmetries is given by the direct sum of two copies of the infinite-dimensional extension of the Maxwell algebra in 3D. The vanishing limit of the cosmological constant yields an infinite-dimensional extension of the extended Bargmann algebra. The proposed set of asymptotic conditions contains to the recently introduced dressed Newton-Cartan (NC) geometries. These configurations are endowed with four charges: energy, angular momentum, rest mass, and spin, with the latter bounded by the rest mass. For smooth configurations, both energy and angular momentum vanish, while the rest mass and the spin are half-integer multiples of the NC geometry rest mass, as it occurs with the energy and the angular momentum of BPS states in AdS$_3$ gravity. The Euclidean continuation of these Galilean configurations defines the G-thermal states, which we demand to have the topology of a solid torus with thermal contractible cycle. Their entropy is holographically recovered from a  Cardy-like formula for the asymptotic growth of states, when we assume that the thermal NC geometry is the ground state of this sector of the theory.}

\begin{document}
\maketitle
\flushbottom

\section{Introduction}

Non-Lorentzian geometries defy our physical intuition based on conventional causal concepts gained along the development of relativistic field theories. The non-Lorentzian realms are reached by different extreme limits of the speed of light $c$. On one hand, we have the geometry behind the ultra-relativistic or Carroll limit \cite{Henneaux:1979vn} (see also \cite{Herfray:2021qmp} and references therein), where $c$ tends to zero. Carroll structures emerge in the physics on null hypersurfaces, and hence they have direct impact on a wide gamut of extreme loci within the universe, namely, from cosmological singularities \cite{Belinsky:1970ew,Belinsky:1982pk,Henneaux:1982qpq,Damour:2002et,Belinski_Henneaux_2017} to the near-horizon black hole physics \cite{Penna:2015gza,Penna:2018gfx,Donnay:2019jiz,Ciambelli:2019lap,Freidel:2022vjq}. Non-relativistic geometrical structures and symmetries, obtained by taking $c$ to infinity, have also been intensively explored in the literature. These possess exciting connections with holography \cite{Taylor:2008tg,Christensen:2013lma,Christensen:2013rfa,Hartong:2014pma,Blair:2024aqz,Fontanella:2024rvn,Fontanella:2024kyl,Guijosa:2025mwh}, strings \cite{Gomis:2000bd,Fontanella:2020eje,Andringa:2012uz,Harmark:2017rpg,Bergshoeff:2018yvt,Oling:2022fft,Fontanella:2022fjd,Fontanella:2022pbm,Fontanella:2022wfj,Fontanella:2026gaq}  and effective phenomena in condensed matter physics \cite{Hartnoll:2009sz,Charmousis:2010zz}, such as fractons \cite{Grosvenor:2021hkn} or the fractional quantum Hall effect \cite{Son:2013rqa}. Indeed, in the latter case the non-relativistic field theory describing some of its aspects is naturally coupled to a Newton--Cartan (NC) background. This geometry dates back earlier, to the beginning of the last century, to Cartan \cite{Cartan1923,Cartan1925}, following Einstein’s general relativity, who pursued a \emph{geometrization} of Newtonian gravity. The geometrical understanding of the gravitational interaction triggered the natural question of a theory invariant under local Galilei transformations
(in analogy to the Lorentz transformations between inertial observers), giving rise to the study of modern non-relativistic theories of gravity (see \cite{Hartong:2022lsy} for a review).

More recently, it was shown in \cite{Andringa:2010it} that the Newton-Cartan geometry (and the Poisson equation of Newtonian gravity) can be recovered by gauging the Bargmann algebra.\footnote{In dimensions $D\geq 3$, the Bargmann algebra is the centrally extended Galilei algebra. The particle interpretation of its irreducible representation singles out the central charge $M$ as the rest mass \cite{Bargmann:1954gh}.} Thus, 
geometrical structures behind the non-relativistic limit of gravity were expected to rely on the Bargmann algebra. It was concluded later that non-relativistic limits of Einstein's General Relativity (obtained after large speed-of-light expansions) naturally lead to generalizations of the NC geometry (also known as torsional NC geometries), which are ultimately associated with extensions of the Bargmann algebra in four and higher dimensions \cite{Hansen:2019pkl,Hansen:2020pqs} (see also \cite{Oling:2022fft}). 

In three spacetime dimensions, the non-relativistic limit of gravity is a Chern-Simons theory for the centrally extended Bargmann algebra \cite{Papageorgiou:2009zc}.\footnote{The Bargmann algebra in $D=3$ accommodates an additional central charge $S$, which can be identified as the intrinsic spin generator \cite{Grigore:1993fz,Bose:1994sj, Gibbons:2003rv}.} In the presence of a cosmological constant $\Lambda$, understood as universal contraction or repulsion depending on the sign of $\Lambda$, the gauge group is given by the doubled extended Newton-Hooke (NH) gauge algebra in 3D \cite{Papageorgiou:2010ud},\footnote{This is also known as exotic Newton-Hooke algebra in some literature (cf. \cite{Alvarez:2007fw}).} hereafter denoted by $\mathfrak{nh}_{\pm}$ (according to $sgn(\Lambda)$). We will refer to this theory as Galilean (A)dS$_3$ gravity.

In this article, we initiate the study of the asymptotic structure of non-relativistic gravitational theories in dimensions greater than two.\footnote{The two-dimensional case of this question was addressed in \cite{Harksen:2026mrf} for the particular case of non-relativistic dS$_2$ gravity. See also the recently introduced Galilean cosmological configurations in two dimensions \cite{Grumiller:2026hwn}.} Motivated by the recent introduction of new configurations -- the dressed NC geometries \cite{Aviles:2026qjl} -- we start with Galilean AdS$_3$ gravity, by determining the appropriate boundary conditions that contain these solutions, together with the corresponding group of asymptotic symmetries governing the boundary dynamics.

In what follows, we introduce a consistent set of asymptotic conditions preserved by an infinite-dimensional extension of $\mathfrak{nh}_{-}$. This is described by six independent arbitrary functions of the circle at infinity. These functions parameterize Galilei superboosts, spatial superrotations, spatial and temporal supertranslations, and two additional towers of infinite-dimensional gauge transformations. Remarkably, the algebra of the asymptotic symmetries is isomorphic to the direct sum of two copies of the infinite-dimensional extension of the Maxwell algebra in 3D, which has been previously obtained in a rather different context in \cite{Caroca:2017onr}, that is to say, through the semigroup expansion method of \cite{Izaurieta:2006zz}, and then in the asymptotic analysis of three-dimensional Maxwell-Chern-Simons gravity in \cite{Concha:2018zeb}. The gauge-theoretical formulation of Galilean gravity allows us to access the thermodynamic properties of the Euclidean continuation of the solutions. We do this by employing the tools and concepts developed in \cite{Bunster:2014mua}. We explicitly show in this way that the G-thermal states, corresponding to the Euclidean continuation of the dressed NC geometries in \cite{Aviles:2026qjl}, possess well-defined thermal properties, unlike the original (non-Euclidean) NC geometries. We also holographically reconstruct the entropy of these Euclidean G-thermal states from a Cardy-like formula in the dual field theory.

The manuscript is organized as follows. In section \ref{sec:Theory}, the gauge theory formulation of Galilean AdS$_3$ gravity as a Chern-Simons theory for the non-degenerate $\mathfrak{nh}_{-}$ algebra is reviewed. We also show that the action principle can be alternatively written as the sum of two Chern-Simons actions for the Nappi-Witten group, by considering that $\mathfrak{nh}_{-}$ is isomorphic to the direct sum of two copies of the Nappi-Witten algebra. In this suitable reformulation, we address the study of the asymptotic structure of the theory, a task that is performed in section \ref{sec:Asymptotics}. There, we provide a set of boundary conditions that contains the recently introduced dressed NC geometries in \cite{Aviles:2026qjl} and is preserved by the aforementioned infinite-dimensional extension of $\mathfrak{nh}_{-}$. The flat limit of the asymptotic symmetry algebra is also taken, obtaining an infinite-dimensional extension of the extended Bargmann algebra in 3D. In section \ref{sec:Thermo}, we focus on the new solution of the theory contained in our set of asymptotic conditions.  We specify its Galilei structures, isometries, and global charges: energy, angular momentum, rest mass, and spin. Regularity properties of the Euclidean configuration are imposed through appropriate holonomy conditions, associated with the topology of a solid torus. The entropy of the G-thermal configuration is then obtained. We also find that the diffeomorphism connecting the G-thermal states with the Euclidean NC geometry induces a duality between high- and low-temperature regimes. The latter in turn yields a Cardy-like formula for the asymptotic growth of states that successfully reproduces the entropy of the G-thermal states, when the Euclidean NC geometry is identified as the ground state. Section \ref{sec:Endings} is devoted to the concluding remarks. Appendix \ref{app:GC} shows explicit expressions for the gauge connections associated with the dressed NC geometries. In Appendix \ref{app:NRlimit}, we take the algebraic contraction representing the non-relativistic limit of the AdS$_3$ algebra $so(2,2)$ endowed with two additional Abelian generators that leads to the doubled extended Newton-Hooke algebra. Euclidean continuation of Galilean AdS$_3$ gravity is performed in Appendix \ref{app:Euclidean}. In Appendix \ref{app:holonmyconditions}, we compute thermal and angular holonomy conditions in the $\mathfrak{nh}_+$ basis. Finally, appendices \ref{app:MatrixRepNW} and \ref{app:MatrixRepsNHs} contain useful matrix representations for the $\mathfrak{nw}$ and $\mathfrak{nh}_{\pm}$ generators, respectively.

\section{Non-relativistic limit of AdS$_3$ gravity}\label{sec:Theory}

\subsection{Galilean AdS$_3$ gravity}
We first review the theory that describes the non-relativistic limit of three-dimensional Einstein gravity with a negative cosmological constant $\Lambda=-1/\ell^2$, namely, Galilean AdS$_3$ gravity \cite{Papageorgiou:2010ud} (also known as extended Bargmann gravity, in the absence of a cosmological constant \cite{Papageorgiou:2009zc,Bergshoeff:2016lwr}). 

The theory can be formulated as a Chern-Simons gauge theory for the two-fold centrally extended Newton-Hooke algebra in 3D ($\mathfrak{nh}_{-}$) \cite{arratia1999classicalsystemsrepresentations21,Gao:2001sr,Alvarez:2007fw}.\footnote{The Newton-Hooke algebra \cite{Bacry:1968zf, Derome:1972} can be thought of as a non-relativistic limit of de Sitter (dS) or anti-de Sitter (AdS) algebra. The limit works as follows: we take $c\to \infty$ and the cosmological constant $\tilde{\Lambda} \to 0$ such that the product $\Lambda=c^2\,\tilde{\Lambda}$ remains finite. Then, the (A)dS algebra becomes the so-called Newton-Hooke algebra, which corresponds to the Galilei algebra in the presence of a universal contraction or repulsion \cite{Gibbons:2003rv}.} The non-vanishing commutation relations of $\mathfrak{nh}_{-}$ read\footnote{Here spatial indices $a,b,c,\dots$ run from 1 to 2, while orientation is chosen in such a way that $\epsilon_{12}=1$.}
\begin{subequations}\label{Eq:extNHalgebra}
\begin{align}
\big[J,P_{a}\big] & =\epsilon_{ab}P_{b}\,,&\big[J,G_{a}\big]&=\epsilon_{ab}G_{b}\,,& \quad \big[H,G_{a}\big]&=\epsilon_{ab}P_{b}\,,\\
[G_{a},P_{b}\big]&=-\epsilon_{ab}M\,,&\big[G_{a},G_{b}\big]  &=-\epsilon_{ab}S\,,&&
\\ \big[P_{a},P_{b}\big] &=-\frac{1}{\ell^{2}}\epsilon_{ab}S\,,& \big[H,P_{a}\big]&=\frac{1}{\ell^{2}}\epsilon_{ab}G_{b}\,.&&
\end{align}
\end{subequations}
The local homogeneous Galilei transformations are spanned by the set of generators $(J,G_a)$, while time and spatial translations are generated by $H$ and $P_a$, respectively. The $U(1)$ generators $M$ and $S$ correspond to the rest mass and intrinsic spin, respectively. 

The most general non-degenerate bilinear form associated with $\mathfrak{nh}_{-}$ is given by
\begin{align}\label{eq:pairingglobal}
\langle H, H\rangle  &= \alpha_0 \,, &\langle J,H\rangle &= \alpha_1\,,& \langle J, J\rangle &= \alpha_{2}\,,\\
\langle H, M\rangle &=\frac{1}{\ell^2} \langle J, S \rangle =  \frac{\alpha_3}{\ell^2}\,, & \langle P_a , P_b \rangle &=\frac{1}{\ell^2}\, \langle G_a,G_b \rangle =- \frac{\alpha_3}{\ell^2} \, \delta_{ab}\,,&&\\
\langle J, M \rangle &=\langle H, S \rangle= -\alpha_4\,,& \langle G_a , P_b \rangle &=\alpha_4\, \delta_{ab}\,,&&
\end{align}
where the constants $\alpha_i$ (with $i=0,\dots,4$) hold the non-degeneracy condition
\begin{equation}
    \frac{(\alpha_{3}^{2}-\ell^{2}\, \alpha^{2}_{4})^4}{\ell^8}\neq0\,.
\end{equation}
Galilean AdS$_3$ gravity corresponds to the non-degenerate case $\alpha_4=-1$ (after appropriate normalization of the generators), while the remaining constants vanish.\footnote{Other choices for the constants $\alpha_i$ could be chosen, for instance, to describe the non-relativistic limit of exotic gravity in three spacetime dimensions.}

The field content is accommodated in the one-form gauge connection
\begin{equation}\label{eq:GC-NH}
    A=e^a P_a +\tau H+\omega J +\omega^a G_a+\mathrm{m} M+\mathrm{s} S\,.
\end{equation}
Here, $e^a$ denotes the spatial dreibein, the one-form $\tau$ denotes the so-called clock-form, and the pair $(\omega, \omega^a)$ denotes the spin connections associated with the local homogeneous Galilei generators. The one-forms $\mathrm{m}$ and $\mathrm{s}$ are the Abelian gauge fields associated with the two $u(1)$ generators added before taking the non-relativistic limit.

The action principle of the theory turns out to be the Chern-Simons form
\begin{equation}\label{eq:CS}
    I_{CS}[A]=\frac{k}{4\pi}\int \Big\langle A\wedge dA+\frac{2}{3}A \wedge A \wedge A\Big\rangle\,,
\end{equation}
with Chern-Simons level $k=1/4G_G$, where $G_G$ is obtained after the rescaling of Newton's gravitational constant $G_N\rightarrow c^{-1}\, G_G$ and taking the limit $c\rightarrow \infty$ \cite{Bergshoeff:2017btm}. The equations of motion are given by the vanishing of the field strength $F=dA+A\wedge  A$, whose components are given by
\begin{equation}\label{eq:F}
F=R^a(P)P_a+R(H)H+R(J)J+R^a(G)G_a+R(M)M+R(S)S\,,
\end{equation}
with
\begin{align}
  R(H)&=d\tau\,,\\
   R^a(P)&=de^a-\epsilon^{ab}\omega \wedge e_b+\epsilon^{ab}\omega_b\wedge \tau\,,\\
   R(M)&=d\mathrm{m}-\epsilon_{ab}\omega^a\wedge e^b\,, 
\end{align}
and
\begin{align}
R(J)&=d\omega\,,\\
R^a(G)&=d\omega^a-\epsilon^{ab}\omega \wedge\omega_b-\frac{1}{\ell^2}\epsilon^{ab}\tau\wedge e_b\,,\\
R(S)&=d\mathrm{s}-\frac{1}{2}\epsilon_{ab}\omega^a\wedge\omega^b-\frac{1}{2\ell^2}\epsilon_{ab}e^a\wedge e^b\,.
\end{align}
The action for Galilean AdS$_3$ gravity -- obtained from the Chern-Simons action in \eqref{eq:CS} -- reads
\begin{equation}\label{eq:Action}
I=\frac{k}{2\pi}\int \Big(\mathrm{m}\wedge R (J)+\tau\wedge R(S)-e^a\wedge R_a(G)+\frac{1}{\ell^2}\epsilon_{ab}\tau \wedge e^a \wedge e^b \Big).
\end{equation}
This action is invariant under infinitesimal gauge transformations
\begin{equation}
    \delta_{\epsilon} A=d\epsilon +[A,\epsilon]\,,
\end{equation}
generated by the Lie algebra parameter
\begin{equation}
    \epsilon= \xi^a P_a +\xi H+\lambda J +\lambda^a G_a+\epsilon_M M+\epsilon_S S\,.
\end{equation}
Then, infinitesimal transformation laws of the various fields under the gauge symmetries go as follows:
\begin{itemize}
    \item For local homogeneous Galilei transformations -- spanned by the pair $(\lambda,\lambda_a)$ -- we have that
\begin{align}\label{eq:boostrans}
    \delta e^a&=\epsilon^{ab} e_b \lambda-\epsilon^{ab}\tau \lambda_b\,,&
    \delta \tau&=0\,,\\
     \delta \omega&=d\lambda\,,&
     \delta \omega^a&=d\lambda^a-\epsilon^{ab}\omega \lambda_b+\epsilon^{ab}\omega_b \lambda\,,\\
     \delta \mathrm{m}&=-\epsilon_{ab}e^a \lambda^{b}\,,&
     \delta \mathrm{s}&=-\epsilon_{ab}\omega^a \lambda^b\,.
\end{align}
\item For local temporal and spatial translations, generated by $(\xi,\xi_a)$, 
 \begin{align}
    \delta e^a&=d\xi^a-\epsilon^{ab} \omega \xi_b+\epsilon^{ab}\omega_b \xi\,,&
    \delta \tau&=d\xi\,,\\
     \delta \omega&=0\,,&
     \delta \omega^a&=\frac{1}{\ell^2}\epsilon^{ab} e_b \xi-\frac{1}{\ell^2}\epsilon^{ab}\tau\xi_b\,,\\
     \delta \mathrm{m}&=-\epsilon_{ab}\omega^a \xi^{b}\,,&
     \delta \mathrm{s}&=-\frac{1}{\ell^2}\epsilon_{ab}e^a \xi^b\,.
\end{align}
\item Finally, $U(1)$ transformations act non-trivially only on the fields $\mathrm{m}$ and $\mathrm{s}$, through the pair of parameters $(\epsilon_M,\epsilon_S)$, as
\begin{equation}
    \delta \mathrm{m}=d\epsilon_M\,,\quad \delta \mathrm{s}=d\epsilon_S\,.
\end{equation}
\end{itemize}
Following \cite{Andringa:2010it}, in order to write the action principle in second-order formalism (given in \cite{Hartong:2016yrf}), we must solve the algebraic constraints
\begin{equation}
    R(H)=0\,,\quad R^a(P)=0\,,\quad R(M)=0\,.
\end{equation}
From here, the spin connections are determined in terms of the spatial dreibein $e^a$, the clock-form $\tau$ and the gauge field $\mathrm{m}$. This task requires introducing the dual vector basis $(n^{\mu},E^{\mu}_a)$, which is determined from the completeness conditions
\begin{equation}\label{eq:cmpleteness}
e_{\mu}^{a}E_{b}^{\mu}=\delta_{b}^{a}\,,\quad \tau_{\mu}n^{\mu}=1\,,\quad n^{\mu}e_{\mu}^{a}=0\,,\quad e_{\mu}^{a}E_{a}^{\nu}+\tau_{\mu}n^{\nu}=\delta_{\mu}^{\nu}\,.
\end{equation}
Note that completeness conditions \eqref{eq:cmpleteness} are subject to the following ambiguity. If we initially account for the Galilei invariant structures $(g^{\mu\nu},\tau_{\mu})$, we cannot determine in a unique way the one-forms dreibein and clock-form, since they could differ by the shifts $e^a_{\mu}\rightarrow e^a_{\mu}+f^a \tau_{\mu}$ and $n^{\mu}\rightarrow n^{\mu}-f^a E^{\mu}_a$, with $f^a$ an arbitrary function. In this case, this freedom is absent, since we determine the dual vector basis $(n^{\mu},E^{\mu}_a)$ from the cotangent one $(\tau_{\mu},e^a_{\mu})$ given in \eqref{eq:GC-NH}.

From the transformation laws of the vector basis, obtained from these completeness conditions
\begin{equation}
    \delta n^{\mu}=-E^{\mu}_an^{\nu}\delta e^a_{\nu}-n^{\mu}n^{\nu}\delta \tau_{\nu}\,,\quad
    \delta E^{\mu}_a=-E^{\mu}_bE^{\nu}_a\delta e^b_\nu-n^{\mu}E^{\nu}_a\delta \tau_{\nu}\,,
\end{equation}
we have that the transformation rules of the inverse spatial vielbein $E^{\mu}_a$ and the normal vector $n^{\mu}$, under internal Galilei transformations, reduce to
\begin{equation}
    \delta E^{\mu}_a=\epsilon_{ab}E^{\mu}_b\lambda\,,\quad \delta n^{\mu}=\epsilon^{ab}E^{^\mu}_a\lambda_b\,,
\end{equation}
respectively. Thus, unlike Carroll structures \cite{Bergshoeff:2014jla,Bergshoeff:2017btm,Campoleoni:2022ebj}, the inverse degenerate metric built from the tetrad $E^{\mu}_a$, defined as $ g^{\mu\nu}=\delta^{ab}E^{\mu}_aE^{\nu}_b$
and the clock form $\tau_{\mu}$ are \emph{invariant} under local homogeneous Galilei transformations, and not the set of orthogonal fields, given by the degenerate metric $g_{\mu\nu}=\delta_{ab}e^a_{\mu}e^b_{\nu}$ and the normal vector $n^{\mu}$.

\subsection{Chern-Simons theory for the Nappi-Witten group}

For forthcoming purposes, related to the analysis of the asymptotic structure of the theory, in this subsection we show how Galilean AdS$_3$ gravity can be alternatively formulated as a Chern-Simons theory for two copies of the so-called Nappi-Witten group \cite{Nappi:1993ie,Figueroa-OFarrill:1999cmq}.\footnote{The Nappi-Witten group corresponds to the isometries of the Nappi-Witten spacetime. This configuration, from a WZW model based on this group, is an exact string theory background describing gravitational plane waves.} This fact is due to the algebraic isomorphism\footnote{This isomorphism can be traced back to the one between the AdS$_3$ algebra $so(2,2)$ and the direct sum of chiral copies of $sl(2,R)$, namely, $so(2,2)\cong sl(2,R)\oplus sl(2,R)$. We review the isomorphism \eqref{eq:isomorphism} from a non-relativistic contraction procedure in Appendix \ref{app:NRlimit}.}
\begin{equation}\label{eq:isomorphism}
    \mathfrak{nh}_{-}\cong \mathfrak{nw} \oplus \mathfrak{nw}\,, 
\end{equation}
where $\mathfrak{nw}$ stands for the Nappi-Witten algebra (see e.g. \cite{Alvarez:2007fw, Papageorgiou:2010ud}). The non-vanishing components of $\mathfrak{nw}$ are given by
\begin{equation}\label{eq:LorentzianNW}
\big[\jmath,g_{m}\big]=m g_{-m}\,,\qquad\big[g_{m},g_{n}\big]=-\frac{1}{2}(m-n)s\,,
\end{equation}
where $m=\pm 1$. This non-semisimple Lie algebra can be understood as the centrally extended Poincar\'e algebra in two dimensions.\footnote{The Nappi-Witten algebra was in fact previously introduced in the context of two-dimensional gravity by Cangemi and Jackiw in \cite{Cangemi:1992bj}.} The presence of the central charge $s$ allows us to endow the algebra with a non-degenerate invariant bilinear form, with non-vanishing components\footnote{The invariant bilinear form of $\mathfrak{nw}$ admits an additional component along $\langle \jmath,\jmath \rangle=\tilde{\mu}$, with $\tilde{\mu}$ an arbitrary constant.}
\begin{equation}\label{eq:pairing}
\langle \jmath,s\rangle=\mu\,,\quad\langle g_{1},g_{1}\rangle=\langle g_{-1},g_{-1}\rangle=-\mu\,,
\end{equation}
with $\mu$ an arbitrary constant.
The isomorphism in \eqref{eq:isomorphism}, between the three-dimensional doubled extended Newton-Hooke algebra and the direct sum of two copies of the Nappi-Witten algebras -- spanned by the generators $(\jmath^{\pm},g^{\pm}_m,s^{\pm})$ -- is realized by the change of basis
\begin{subequations}\label{eq:NW-NH}
\begin{align}
\jmath^{\pm} & =\frac{1}{2}\left(J\pm\ell H\right)\,, \qquad \quad s^{\pm}  =\frac{1}{2}\left(S\pm\ell M\right)\,,\\
g_{1}^{\pm} & =\frac{1}{2}\left(G_{1}\pm\ell P_{1}\right)\,, \qquad  g_{-1}^{\pm}  =\frac{1}{2}\left(G_{2}\pm\ell P_{2}\right)\,.
\end{align}
\end{subequations}
The action principle in \eqref{eq:Action} can then be expressed as
\begin{equation}\label{eq:CSforms}
I[A^+,A^-]=I_{CS}[A^+]+I_{CS}[A^-]\,,
\end{equation}
where the gauge connections $A^{\pm}$ for each Nappi-Witten group read
\begin{equation}\label{eq:Apm}
A^{\pm}=\left(W^A \pm \frac{1}{\ell} E^A\right)J^{\pm}_A\,.
\end{equation}
Here, the gauge connection in \eqref{eq:GC-NH} has been compactly written as\footnote{Capital Latin indices $A,B,\dots$ run from 0 to 3. For instance, in the case of $J_A$ we have that $J_0=J$, ${J}_a=G_a$ (with $a=1,2$) and ${J}_3=S$.} 
\begin{equation}
A=W^AJ_A+E^AP_A\,,
\end{equation} 
 where  $J_A=\{J,G_a,S\}$ and $P_A=\{H,P_a,M\}$ nest the $\mathfrak{nh}_{-}$ generators, while $J^{\pm}_A=\{\jmath^{\pm},g^{\pm}_a,s^{\pm}\}$ stand for the $\mathfrak{nw}$ generators (where it is understood that $g^{\pm}_2=g^{\pm}_{-1}$).  We have chosen the pairing constants in \eqref{eq:pairing} for each copy as $\mu^{\pm}=\pm\ell/2$, so that we retrieve \eqref{eq:Action} from \eqref{eq:CSforms}. The theory is then invariant under the infinitesimal gauge transformations
\begin{equation}
\delta A^{\pm}=d\epsilon^{\pm}+[A^{\pm},\epsilon^{\pm}]\,,
\end{equation}
generated by the Lie algebra parameters $\epsilon^{\pm}$ for the Nappi-Witten algebras. Equations of motion in turn amount to the vanishing of the field strength for each copy, i.e., $F^{\pm}=0$\,.

\section{Asymptotic structure}\label{sec:Asymptotics}
\subsection{Asymptotic conditions}
We proceed to formulate asymptotic conditions for the non-relativistic limit of AdS$_3$ gravity. We closely follow the approach of \cite{Bunster:2014mua}. The entire radial dependence (denoted by the radial coordinate $0<r<\infty$) is contained within permissible group elements $b_{\pm}=b_{\pm}(r)$, specified in section \ref{sec:Thermo}, so that 
\begin{equation}
    A^{\pm}(t,r,\phi)=b^{-1}_{\pm}a^{\pm}(t,\phi)b_{\pm}+b^{-1}_{\pm}db_{\pm}\,,
\end{equation}
where the auxiliary gauge fields $a^{\pm}$ -- devoid from both radial component and dependence -- have the form
\begin{equation}
    a^{\pm}=a^{\pm}_{\phi}d\phi+  a^{\pm}_{t}dt\,,
\end{equation}
where $ -\infty <t<\infty$ and $\phi\sim \phi + 2\pi$ correspond to the temporal and angular coordinates, respectively. Their specific forms are chosen by requiring that the isometry group of the vacuum corresponds to the doubly extended Newton-Hooke group, that they yield integrable/finite charges, and that they contain interesting solutions, such as those recently introduced in \cite{Aviles:2026qjl}. Taking into account these criteria, we propose the following components for the auxiliary gauge connections
\begin{align}  a^{\pm}_{\phi}&=e^{\alpha^{\pm}}\jmath^{\pm}+\beta^{\pm}g^{\pm}_{\pm 1}+\gamma^{\pm}s^{\pm}\,,\label{eq:aphi}\\
    a^{\pm}_{t}&=\Lambda^{\pm}[\mu^{\pm}_{\mathcal{J}},\mu^{\pm}_{\mathcal{G}},\mu^{\pm}_{\mathcal{S}}]\,,\label{eq:at}
\end{align}
where the dynamical fields $\alpha^{\pm}$, $\beta^{\pm}$ and $\gamma^{\pm}$ are arbitrary functions of time $t$ and the angular coordinate $\phi$. The functions $ \Lambda^{\pm}$ defining the Lagrange multipliers $a^{\pm}_t$ in \eqref{eq:at}
\begin{align}
    \Lambda^{\pm}[\mu^{\pm}_{\mathcal{J}},\mu^{\pm}_{\mathcal{G}},\mu^{\pm}_{\mathcal{S}}]&=e^{\alpha^{\pm}}\mu^{\pm}_{\mathcal{J}}\jmath^{\pm}+\Big(\beta^{\pm} \mu^{\pm}_{\mathcal{J}}\mp(\alpha^{\pm})'\mu^{\pm}_{\mathcal{G}}\mp(\mu^{\pm}_{\mathcal{G}})'\Big)g^{\pm}_{\pm 1}
+e^{\alpha^{\pm}}\mu^{\pm}_{\mathcal{G}}g^{\pm}_{\mp1}\nonumber\\
&\quad+\left[\gamma^{\pm}\mu^{\pm}_{\mathcal{J}}\mp(e^{-\alpha^{\pm}}\beta^{\pm})'\mu^{\pm}_{\mathcal{G}}\mp e^{-2\alpha^{\pm}}\beta^{\pm}(e^{\alpha^{\pm}}\mu^{\pm}_{\mathcal{G}})'\right.\nonumber\\
&\quad\quad\quad\left.+e^{\alpha^{\pm}}\mu^{\pm}_{\mathcal{S}}+e^{-\alpha^{\pm}}(\mu^{\pm}_{\mathcal{S}})''+e^{-\alpha^{\pm}}\left((\alpha^{\pm})'\mu^{\pm}_{\mathcal{S}}\right)' \right]s^{\pm}\,,
\end{align}
possess the most general form that is consistent with the asymptotic symmetry group, i.e., they are proportional to the gauge symmetry parameters that preserve the form of $a_\phi^\pm$ (following the reasoning in \cite{Henneaux:2013dra}). The latter condition requires the introduction of the arbitrary functions (on $t$ and $\phi$) $\mu^{\pm}_{\mathcal{J}}$, $\mu^{\pm}_{\mathcal{G}}$ and $\mu^{\pm}_{\mathcal{S}}$, considered to be fixed without variation throughout this work.\footnote{The functions $\mu^{\pm}_{\mathcal{J}}$, $\mu^{\pm}_{\mathcal{G}}$ and $\mu^{\pm}_{\mathcal{S}}$, referred to as chemical potentials in the literature, could also have functional dependence consistent with the preservation of the boundary conditions. Specific choices for the chemical potentials connect the spacetime dynamics with integrable systems. See for instance \cite{Perez:2016vqo,Fuentealba:2017omf,Cardenas:2021vwo,Lara:2024cie,Cardenas:2024hah,Cardenas:2025qqi,Pino:2025crn,Cardenas:2026xjj}.} The primes denote derivatives with respect to $\phi$.

Preservation of the angular component of the auxiliary gauge connections in \eqref{eq:aphi} is ensured provided the gauge parameters $\epsilon^{\pm}$ take the form
\begin{equation}\label{eq:eps}
\epsilon^{\pm}=\Lambda^{\pm}\left[\epsilon^{\pm}_{\mathcal{J}},\epsilon^{\pm}_{\mathcal{G}},\epsilon^{\pm}_{\mathcal{S}}\right]\,,
\end{equation}
and the transformation laws read
\begin{align}
\delta\alpha^{\pm} & =(\alpha^{\pm})'\epsilon^{\pm}_{\mathcal{J}}+(\epsilon^{\pm}_{\mathcal{J}})^{'}\,,\\
\delta\beta^{\pm} & =\mp e^{2\alpha^{\pm}}\epsilon^{\pm}_{\mathcal{G}}+\left(\beta^{\pm}\epsilon^{\pm}_{\mathcal{J}}\mp(\alpha^{\pm})'\epsilon^{\pm}_{\mathcal{G}}\mp(\epsilon^{\pm}_{\mathcal{G}})'\right)^{'}\,,\\
\delta\gamma^{\pm} & =\mp\beta^{\pm} e^{\alpha^{\pm}}\epsilon^{\pm}_{\mathcal{G}}+\left[ \gamma^{\pm}\epsilon^{\pm}_{\mathcal{J}}\mp\left(e^{-\alpha^{\pm}}\beta^{\pm}\right)^{'}\epsilon^{\pm}_{\mathcal{G}}\mp e^{-2\alpha^{\pm}}\beta^{\pm}\left(e^{\alpha^{\pm}}\epsilon^{\pm}_{\mathcal{G}}\right)'\right]^{'} \nonumber\\
&\quad+\left[e^{\alpha^{\pm}}\epsilon^{\pm}_{\mathcal{S}}+e^{-\alpha^{\pm}}(\epsilon^{\pm}_{\mathcal{S}})^{''}+e^{-\alpha^{\pm}}\left((\alpha^{\pm})'\epsilon^{\pm}_{\mathcal{S}}\right)^{'}\right]^{'}\,.
\end{align}
The gauge parameters $\epsilon^{\pm}_{\mathcal{J}}$, $\epsilon^{\pm}_{\mathcal{G}}$ and $\epsilon^{\pm}_{\mathcal{S}}$ are considered to be field-independent arbitrary functions of time and angular coordinates.

Preservation of the time component $a_{t}^{\pm}$ in \eqref{eq:at} under the action of the gauge parameters \eqref{eq:eps} yields both the equations of the motion
\begin{subequations}\label{eq:Eoms}
    \begin{align}
\dot{\alpha}^{\pm} & =(\alpha^{\pm})^{\prime }\mu^{\pm}_{\mathcal{J}}+(\mu^{\pm}_{\mathcal{J}})^{\prime}\,,\\
\dot{\beta}^{\pm} & =\mp e^{2\alpha^{\pm}}\mu^{\pm}_{\mathcal{G}}+\left(\beta^{\pm}\mu^{\pm}_{\mathcal{J}}\mp(\alpha^{\pm})^{\prime}\mu^{\pm}_{\mathcal{G}}\mp(\mu^{\pm}_{\mathcal{G}})^{\prime}\right)^{\prime}\,,\\
\dot{\gamma}^{\pm} & =\mp\beta^{\pm} e^{\alpha^{\pm}}\mu^{\pm}_{\mathcal{G}}+\left[ \gamma^{\pm}\mu^{\pm}_{\mathcal{J}}\mp\left(e^{-\alpha^{\pm}}\beta^{\pm}\right)^{\prime}\mu^{\pm}_{\mathcal{G}}\mp e^{-2\alpha^{\pm}}\beta^{\pm}\left(e^{\alpha^{\pm}}\mu^{\pm}_{\mathcal{G}}\right)^{\prime}\right]^{\prime} \nonumber\\
&\quad+\left[e^{\alpha^{\pm}}\mu^{\pm}_{\mathcal{S}}+e^{-\alpha^{\pm}}(\mu^{\pm}_{\mathcal{S}})^{\prime\prime}+e^{-\alpha^{\pm}}\left((\alpha^{\pm})^{\prime}\mu^{\pm}_{\mathcal{S}}\right)^{\prime}\right]^{\prime}\,,
\end{align}
\end{subequations}
and the following ``chirality'' conditions on the gauge parameters
\begin{align}
\dot{\epsilon}^{\pm}_{\mathcal{J}} & =\mu^{\pm}_{\mathcal{J}}(\epsilon^{\pm}_{\mathcal{J}})'-(\mu_{\mathcal{J}}^{\pm})'\epsilon^{\pm}_{\mathcal{J}}\,,\\
\dot{\epsilon}^{\pm}_{\mathcal{G}} & =\mu^{\pm}_{\mathcal{J}}(\epsilon^{\pm}_{\mathcal{G}})'-(\mu^{\pm}_{\mathcal{J}})'\epsilon_{\mathcal{G}}^{\pm}+\mu^{\pm}_{\mathcal{G}}(\epsilon^{\pm}_{\mathcal{J}})'-(\mu^{\pm}_{\mathcal{G}})'\epsilon^{\pm}_{\mathcal{J}}\,,\\
\dot{\epsilon}^{\pm}_{\mathcal{S}} & =\mu^{\pm}_{\mathcal{G}}(\epsilon^{\pm}_{\mathcal{G}})'-(\mu^{\pm}_{\mathcal{G}})'\epsilon^{\pm}_{\mathcal{G}}+\mu^{\pm}_{\mathcal{S}}(\epsilon^{\pm}_{\mathcal{J}})'-(\mu^{\pm}_{\mathcal{S}})'\epsilon^{\pm}_{\mathcal{J}}+\mu^{\pm}_{\mathcal{J}}(\epsilon^{\pm}_{\mathcal{S}})'-(\mu^{\pm}_{\mathcal{J}})'\epsilon^{\pm}_{\mathcal{S}}\,.
\end{align}

We have successfully determined the action of the asymptotic symmetry group on our boundary conditions by specifying both transformation laws and the form of the parameters generating the infinitesimal gauge transformation. We now proceed to determine the algebraic structure behind the group action by determining the canonical generators of the asymptotic symmetries and their corresponding algebra.

\subsection{Charges and asymptotic symmetry algebra}

In order to obtain the canonical generators of the asymptotic symmetries, we make use of the Regge-Teitelboim approach \cite{Regge:1974zd} for the case of Chern-Simons theories (see e.g. \cite{Balachandran:1991dw,Banados:1994tn,Carlip:2005zn}). This is done by direct replacement of our boundary conditions in the surface integral
\begin{equation}\label{eq:chargeCS}
    \delta Q[\epsilon^{+},\epsilon^{-}]=\delta Q^{+}[\epsilon^+]+\delta Q^{-}[\epsilon^{-}]\,,
\end{equation}
where
\begin{equation}
    \delta Q^{\pm}[\epsilon^{\pm}]=-\frac{k}{2\pi}\oint d\phi\,\big\langle \epsilon^{\pm},\delta a^{\pm}_{\phi} \big\rangle\,,
\end{equation}
which become
\begin{equation}\label{eq:dQ}
   \delta Q^{\pm}[\epsilon^{\pm}]=\mp\frac{k\ell}{4\pi}\oint d\phi \left(\epsilon^{\pm}_{\mathcal{J}}\delta \mathcal{J}^{\pm}+\epsilon^{\pm}_{\mathcal{G}}\delta \mathcal{G}^{\pm}+\epsilon^{\pm}_{\mathcal{S}}\delta \mathcal{S}^{\pm}\right)\,,
\end{equation}
with
\begin{subequations}
\begin{align}
\mathcal{J}^{\pm} & =e^{\alpha^{\pm}}\gamma^{\pm}-\frac{1}{2}(\beta^{\pm})^{2}\,, \label{eq:Jpm} \\
\mathcal{G}^{\pm} &=\pm \left[(\alpha^{\pm})'\beta^{\pm}-(\beta^{\pm})' \right]\,,\label{eq:Red2}\\
\mathcal{S}^{\pm} & =\frac{1}{2}\left[e^{2\alpha^{\pm}}+2(\alpha^{\pm})''-(\alpha^{\pm})'\,^{2}\right]\,. \label{eq:Spm}
\end{align}
\end{subequations}
Once we have the expression for the charges, which can be directly integrated by recalling that gauge parameters are fixed without variation in \eqref{eq:dQ}, we proceed to obtain the asymptotic symmetry algebra by means of the identity
 \begin{equation}
     \{Q^{\pm}_{\epsilon_1},Q^{\pm}_{\epsilon_2}\}=\delta_{\epsilon_2} Q^{\pm}_{\epsilon_1}\,,
 \end{equation}
where quantities in the Poisson brackets are taken at equal time slice $t_0$. The latter identity makes use of the transformation laws of the charge densities
 \begin{align}
\delta\mathcal{J}^{\pm} & =2\mathcal{J}^{\pm}(\epsilon^{\pm}_{\mathcal{J}})'+(\mathcal{J}^{\pm})'\epsilon^{\pm}_{\mathcal{J}}\nonumber \\
&\quad+2\mathcal{G}^{\pm}(\epsilon^{\pm}_{\mathcal{G}})'+(\mathcal{G}^{\pm})'\epsilon^{\pm}_{\mathcal{G}}+2\mathcal{S}^{\pm}(\epsilon^{\pm}_{\mathcal{S}})'+(\mathcal{S}^{\pm})'\epsilon^{\pm}_{\mathcal{S}}+(\epsilon^{\pm}_{\mathcal{S}})'''\,,\\
\delta\mathcal{G}^{\pm} & =2\mathcal{G}^{\pm}(\epsilon^{\pm}_{\mathcal{J}})'+(\mathcal{G}^{\pm})'\epsilon^{\pm}_{\mathcal{J}}+2\mathcal{S}^{\pm}(\epsilon^{\pm}_{\mathcal{G}})'+(\mathcal{S}^{\pm})'\epsilon^{\pm}_{\mathcal{G}}+(\epsilon^{\pm}_{\mathcal{G}})'''\,,\\
\delta\mathcal{S}^{\pm} & =2\mathcal{S}^{\pm}(\epsilon^{\pm}_{\mathcal{J}})'+(\mathcal{S}^{\pm})'\epsilon^{\pm}_{\mathcal{J}}+(\epsilon^{\pm}_{\mathcal{J}})'''\,.
\end{align}
If we expand the fields in Fourier modes as follows 
\begin{equation}\label{eq:Xpm}
X^{\pm}=\mp \frac{2}{k\ell} \sum_n X^{\pm}_n e^{-in\phi}\,,
\end{equation} 
the non-vanishing components of the asymptotic symmetry algebra read
\begin{align}
i\{\mathcal{J}^{\pm}_m,\mathcal{J}^{\pm}_n\}&=(m-n)\mathcal{J}^{\pm}_{m+n}\,,\\
i\{\mathcal{J}^{\pm}_m,\mathcal{S}^{\pm}_n\}&=(m-n)\mathcal{S}^{\pm}_{m+n}\pm\frac{k\ell}{2}m^3\delta_{m+n,0}\,,\label{eq:JwithScomm}\\
i\{\mathcal{J}^{\pm}_m,\mathcal{G}^{\pm}_n\}&=(m-n)\mathcal{G}^{\pm}_{m+n}\,,\\
i\{\mathcal{G}^{\pm}_m,\mathcal{G}^{\pm}_n\}&=(m-n)\mathcal{S}^{\pm}_{m+n}\pm\frac{k\ell}{2}m^3\delta_{m+n,0}\,.
\end{align}
One of the copies of this algebra turns out to be the infinite-dimensional extension of the three-dimensional Maxwell algebra previously found in \cite{Caroca:2017onr} through the semigroup expansion method \cite{Izaurieta:2006zz}, and also by performing the study of the asymptotic symmetries of three-dimensional Chern-Simons gravity for the Maxwell algebra in \cite{Concha:2018zeb, Hofenstock:2025xoc}. Note that the Nappi-Witten algebra is retrieved with the following identification of the $\mathfrak{nw}$ generators
\begin{equation}
\jmath^{\pm}=i\mathcal{J}^{\pm}_0\,,\quad g^{\pm}_{1}=\mathcal{G}^{\pm}_1+\mathcal{G}^{\pm}_{-1}\,,\quad g^{\pm}_{-1}=-i\left(\mathcal{G}^{\pm}_1-\mathcal{G}^{\pm}_{-1}\right)\,,\quad s^{\pm}=-i(4\mathcal{S}^{\pm}_0\pm k\ell)\,.
\end{equation}
Thus, this asymptotic symmetry algebra can be understood as an infinite-dimensional extension of the Nappi-Witten algebra as well.\footnote{See \cite{Despontin:2025svw} for other infinite-dimensional extensions that arise from asymptotic symmetries of Nappi-Witten spacetimes in four dimensions.} The identification with the three-dimensional doubled extended Newton-Hooke algebra \eqref{Eq:extNHalgebra} can be readily obtained by inverting the change of basis \eqref{eq:NW-NH}.

\subsection{Infinite-dimensional extension of the extended Bargmann algebra}

In order to take the flat limit $\ell\rightarrow \infty$ of the obtained asymptotic symmetry algebra, the following change of basis is proposed
\begin{subequations}
\begin{align}
 \mathcal{L}_n &= \mathcal{J}^+_n + \mathcal{J}^{-}_{n}\,, & \mathcal{H}_n &={-} \frac{1}{\ell}\, \left(\mathcal{J}^+_n - \mathcal{J}^{-}_{n}\right)\,,\label{eq:LandH}\\
\mathcal{G}_n &= \mathcal{G}^+_n + \mathcal{G}^{-}_{n}\,,& \mathcal{P}_n&=\frac{1}{\ell}\, \left( \mathcal{G}^+_n - \mathcal{G}^{-}_{n}\right)\,, \\
\mathcal{S}_n &= -\left(\mathcal{S}^+_n + \mathcal{S}^{-}_{n}\right)\,, & \mathcal{M}_n &={-}\frac{1}{\ell}\,\left(\mathcal{S}^+_n - \mathcal{S}^{-}_{n}\right)\,.\label{eq:SandM}
\end{align}
\end{subequations}
 This change of basis is chosen so that the resulting algebra stands for an infinite-dimensional extension of $\mathfrak{nh}_-$. The algebra of the canonical generators in this suitable new basis reads as follows. First, we have that spatial superrotations $\mathcal{L}_n$ satisfy the (centerless) Virasoro subalgebra
\begin{equation}
   i\left\{ \mathcal{L}_m, \mathcal{L}_n \right\} = (m-n)\,\mathcal{L}_{m+n}\,. 
\end{equation}
The remaining canonical generators, to wit, Galilei superboosts $\mathcal{G}_n$, time supertranslations $\mathcal{H}_n$, spatial supertranslations $\mathcal{P}_n$ together with the infinite-dimensional generators $\mathcal{M}_n$ and $\mathcal{S}_n$,  transform as $sl(2,R)$ tensors of conformal weight two with central terms in the $(\mathcal L_{m}, \mathcal M_{n})$ bracket;
\begin{subequations}
\begin{align}
i\left\{ \mathcal{L}_m, \mathcal{G}_n\right\} &= (m-n) \,
\mathcal{G}_{m+n}\,,\\
i\left\{ \mathcal{L}_m,\mathcal{P}_n \right\} &=(m-n)\, 
\mathcal{P}_{m+n}\,,\\ 
i\left\{\mathcal{L}_m, \mathcal{H}_n \right\} &= (m-n)\, \mathcal{H}_{m+n}\,,\\
i\left\{  \mathcal{L}_m, \mathcal{M}_n\right\} &=  (m-n)\, \mathcal{M}_{m+n}-km^3\delta_{m+n,0}\,,\\
i\left\{  \mathcal{L}_m, \mathcal{S}_n\right\} &=  (m-n)\, \mathcal{S}_{m+n}\,.
\end{align}
\end{subequations}
The Poisson brackets involving time supertranslations are given by
\begin{subequations}
\begin{align}
i\left\{ \mathcal{H}_m, \mathcal{H}_n \right\} &= \frac{1}{\ell^2} (m-n)\, \mathcal{L}_{m+n}\,,\\
i\left\{ \mathcal{H}_m,\mathcal{P}_n \right\} &= {-}\frac{1}{\ell^2}\, (m-n)\, \mathcal{G}_{m+n}\,,\\
i\left\{ \mathcal{H}_m, \mathcal{G}_n\right\} &={-}(m-n)\,\mathcal{P}_{m+n}\\
i\left\{ \mathcal{H}_m, \mathcal{S}_n \right\} &=- (m-n)\, \mathcal{M}_{m+n}+km^3\delta_{m+n,0}\,,\\
 i\left\{ \mathcal{H}_m, \mathcal{M}_n \right\} &= -\frac{1}{\ell^2}\, (m-n)\, \mathcal{S}_{m+n}\,.
\end{align}
\end{subequations}
From here we can see that $\mathcal{H}_n$ rotates spatial supertranslations into Galilei superboosts (which also happens for $\mathfrak{nh}_{-}$ in \eqref{Eq:extNHalgebra}, but between spatial translations and boosts), while the generator $\mathcal{M}_n$ is rotated into $\mathcal{S}_n$. There is no similar behavior in $\mathfrak{nh}_-$ as the rest mass and spin correspond to central charges. Finally, we have that the subset $(\mathcal{P}_n,\mathcal{G}_n,\mathcal{M}_n,\mathcal{S}_n)$ form a subalgebra with nonvanishing Poisson brackets
\begin{subequations}\label{eq:Ideal}
\begin{align}
i\left\{\mathcal{G}_m,\mathcal{G}_n \right\} &=-(m-n) \, \mathcal{S}_{m+n} \\
i\left\{ \mathcal{P}_m,\mathcal{P}_n \right\} &=- \frac{1}{\ell^2}\,(m-n) \,\mathcal{S}_{m+n}\\
i\left\{ \mathcal{G}_m, \mathcal{P}_n \right\} &=   {-} (m-n) \, \mathcal{M}_{m+n}+km^3\delta_{m+n,0}\,, 
\end{align}
\end{subequations}
which turns out to be a non-abelian ideal of the asymptotic symmetry algebra, reflecting the (expected) non-semisimplicity of this infinite-dimensional extension of $\mathfrak{nh}_{-}$.

The wedge algebra, spanned by $\mathcal L_0$, $\mathcal H_0$, $\mathcal G_{\pm1}$, $\mathcal P_{\pm1}$, $\mathcal M_0$ and $\mathcal S_0$, reproduces the doubly extended Newton--Hooke algebra \eqref{Eq:extNHalgebra}, through the identification
\begin{equation}
\begin{aligned}
  J&=i\mathcal L_0\,, & H&={-}i\mathcal H_0\,, \\
  G_1&=\tfrac12\left(\mathcal G_1+\mathcal G_{-1}\right), & G_2&=-\tfrac{i}{2}\left(\mathcal G_1-\mathcal G_{-1}\right),\\
  P_1&=\tfrac12\left(\mathcal P_1+\mathcal P_{-1}\right), & P_2&=-\tfrac{i}{2}\left(\mathcal P_1-\mathcal P_{-1}\right),\\
  M&=i\left(\mathcal M_0-\tfrac{k}{2}\right), & S&=i\,\mathcal S_0\,.
\end{aligned}
\label{eq:globalid}
\end{equation}
The shift in $M$ is exactly the rest mass of the Newton-Cartan geometry, $\mathcal M_{\rm NC}=k/2$ in \eqref{eq:NHrestmass}. Then, the global generator $M$ measures $\mathcal M-\mathcal M_{\rm NC}$.

The flat limit is now straightforward. Since the central charges do not depend on $\ell$, and every term that should disappear carries an explicit factor $1/\ell^2$, no further rescaling of the generators is needed. The $\ell\to\infty$ limit yields the nonvanishing Poisson brackets
\begin{subequations}\label{eq:ID-Bargmann}
\begin{align}
  i\{\mathcal L_m,\mathcal L_n\}&=(m-n)\,\mathcal L_{m+n}\,,\\
  i\{\mathcal L_m,X_n\}&=(m-n)\,X_{m+n}\,,\qquad X\in\left(\mathcal G,\mathcal P,\mathcal H,\mathcal S\right)\,,\\
  i\{\mathcal L_m,\mathcal M_n\}&=(m-n)\,\mathcal M_{m+n}-k\,m^3\delta_{m+n,0}\,,\\
  i\{\mathcal H_m,\mathcal G_n\}&={-}(m-n)\,\mathcal P_{m+n}\,,\\
  i\{\mathcal H_m,\mathcal S_n\}&=-(m-n)\,\mathcal M_{m+n}+k\,m^3\delta_{m+n,0}\,,\\
  i\{\mathcal G_m,\mathcal G_n\}&=-(m-n)\,\mathcal S_{m+n}\,,\\
  i\{\mathcal G_m,\mathcal P_n\}&={-}(m-n)\,\mathcal M_{m+n}+k\,m^3\delta_{m+n,0}\,.
\end{align}
\end{subequations}
The identification in \eqref{eq:globalid} reproduces the extended Bargmann algebra as a finite subalgebra of \eqref{eq:ID-Bargmann}. In consequence, \eqref{eq:ID-Bargmann} can be regarded as an infinite-dimensional extension of the extended Bargmann algebra in three dimensions. The precise set of boundary conditions from which this asymptotic symmetry algebra emerges will be studied elsewhere.

\section{Dressed Newton-Cartan geometries}\label{sec:Thermo}

Henceforth, we explore the interesting class of solutions found in \cite{Aviles:2026qjl},  which are contained in our set of boundary conditions. We will determine their Galilei structures, isometries, global charges, and thermal properties of their Euclidean continuation by taking advantage of the gauge-theoretical formulation of Euclidean-Galilei AdS$_3$ gravity (see appendix \ref{app:Euclidean}).

\subsection{Galilean structures, isometries and global charges}

We incorporate the radial dependence through suitable permissible group elements $b_{\pm}(r)$. The class of configurations describing solutions within our boundary conditions is given by
\begin{equation}\label{eq:Apmradial}
    A^{\pm}(t,r,\phi)=b^{-1}_{\pm}a^{\pm}(t,\phi)b_{\pm}+b^{-1}_{\pm}db_{\pm}\,,
\end{equation}
where
\begin{equation}\label{eq:groupelementpm}
    b_{\pm}(r)=e^{\lambda_{\pm}(r)g^{\pm}_{-1}}e^{\rho^{\pm}g^{\pm}_{\mp1}}\,,
\end{equation}
with
\begin{equation}\label{eq:functionsgroupelementpm}
    \lambda_{\pm}(r)=\pm \frac{2e^{\alpha^{\pm}}}{e^{\alpha^{+}}+e^{\alpha^{-}}}\frac{r}{\ell}\,,\quad \rho^{\pm}=\pm \beta^{\pm}e^{-\alpha^{\pm}}\,.
\end{equation}
Specifically, we consider configurations in the rest frame, namely, with constant phase space fields $\alpha^{\pm}$, $\beta^{\pm}$ and $\gamma^{\pm}$ and constant chemical potentials $\mu^{\pm}_{\mathcal{J}}$ and $\mu^{\pm}_{\mathcal{S}}$, so that the linear momentum vanishes \cite{Bunster:2014mua}. The equations of motion \eqref{eq:Eoms} then imply the vanishing of $\mu^{\pm}_{\mathcal{G}}$.

Galilei building blocks for the gauge connection in the Newton-Hooke basis can be read from \eqref{eq:Apm}. The degenerate metric constructed from the spatial dreibein $e^a$ -- going along the spatial translations $P_a$ -- is given by (see Appendix \ref{app:GC})
\begin{equation}\label{eq:degenerate}
ds^{2}=e_{a}e_{b}\delta^{ab}=dr^{2}+g^{2}r^{2}\left(d\phi+a\frac{dt}{\ell}\right)^{2}\,,
\end{equation}
where the constants $g$ and $a$ are given by
\begin{equation}
g=\frac{e^{2\alpha^{+}}+e^{2\alpha^{-}}}{e^{\alpha^{+}}+e^{\alpha^{-}}}\,,\qquad a=\ell\left(\frac{e^{2\alpha^{+}}\mu_{\mathcal{J}}^{+}+e^{2\alpha^{-}}\mu_{\mathcal{J}}^{-}}{e^{2\alpha^{+}}+e^{2\alpha^{-}}}\right)\,,\label{eq:Aa}
\end{equation}
respectively. The clock-form $\tau$ reads
\begin{equation}
\tau=\frac{\ell}{2}\left(e^{\alpha^{+}}\mu_{\mathcal{J}}^{+}-e^{\alpha^{-}}\mu_{\mathcal{J}}^{-}\right)dt+\frac{\ell}{2}\left(e^{\alpha^{+}}-e^{\alpha^{-}}\right)d\phi\,,
\end{equation}
being closed $(d\tau=0)$, as expected. The components of the rest mass field $\mathrm{m}_{\mu}$ and spin field $\mathrm{s}_{\mu}$ can be found in \eqref{eq:m} and \eqref{eq:s}, respectively.

This configuration takes the form of the solution introduced in \cite{Aviles:2026qjl} by fixing the value of the Lagrange multipliers as $\mu^{\pm}_{\mathcal{J}}=\pm 1$ and $\mu^{\pm}_{\mathcal{S}}=0$. We must additionally switch off the constant $\beta^{-}$ (which can always be done after the action of a permissible left copy group element along $g^{-}_{+1}$). The inverse metric, constructed from the inverse dreibein $E^{\mu}_a$ is then given by
\begin{equation}
g^{\mu\nu}\partial_{\mu}\partial_{\nu}=\delta^{ab}E^{\mu}_aE^{\nu}_b\partial_{\mu}\partial_{\nu}=\partial_r^2+\frac{1}{\alpha^2 g^2 r^2}\left(\partial_{\phi}-\Omega\partial_t\right)^2\,,
\end{equation}
where $\Omega=a/\ell(1+\alpha)$ is the angular velocity of the solution (cf. \cite{Aviles:2026qjl}).  The clock form and the remaining Abelian fields ($\mathrm{m}$ and $\mathrm{s}$) then become
\begin{align}
\tau&=\frac{g}{2}\Big[(1+\alpha)\ell dt+a d\phi\Big]\,,\\
\mathrm{m}&=\frac{g}{2}\left[(2-\alpha)\left(\frac{r^2}{\ell^2}+A\right)\ell dt+\left(\frac{2+\alpha}{1+\alpha}\right)\left(\frac{r^2}{\ell^2}+B\right)ad\phi\right]\,, \label{eq:m41}\\
\mathrm{s}&=\frac{g}{2\ell}\left[\left(\frac{2+\alpha}{1+\alpha}\right)\left(\frac{r^2}{\ell^2}+B\right)adt+(2-\alpha)\left(\frac{r^2}{\ell^2}+A\right)\ell d\phi\right]\,,
\end{align}
where
\begin{align}
A&=\frac{\left(e^{\alpha^{+}}+e^{\alpha^{-}}\right)^2}{2\left(e^{3\alpha^{+}}+e^{3\alpha^{-}}\right)}\left(\gamma^{+}+\gamma^{-}-\frac{1}{2} e^{-\alpha^{+}}(\beta^{+})^2\right)\,,\\
B&=\frac{\left(e^{\alpha^{+}}+e^{\alpha^{-}}\right)^2}{2\left(e^{3\alpha^{+}}-e^{3\alpha^{-}}\right)}\left(\gamma^{+}-\gamma^{-}-\frac{1}{2} e^{-\alpha^{+}}(\beta^{+})^2\right)\,.
\end{align}
The constant $\alpha$ is given by
\begin{equation}
\alpha=\sqrt{1-\frac{a^2}{\ell^2}}\,.
\end{equation}
From here we can see that the magnitude of the rotation parameter $a$ is bounded from above as $a^2\leq \ell^2$, which is in full agreement with the definition in \eqref{eq:Aa} after the aforementioned fixing of the Lagrange multipliers. This bound has direct consequences on global charges, in particular on the rest mass and spin, as shown below.

The global charges of the configuration associated with diffeomorphisms; the energy $\mathcal{E}=Q[\partial_t]$ and the angular momentum $\mathcal{L}=Q[\partial_\phi]$ are obtained using the relation $\epsilon^{\pm}=-\xi^{\mu}A^{\pm}_{\mu}$ \cite{Witten:1988hc} in the expression for the variation of the charge \eqref{eq:chargeCS}. Then, we have
\begin{align}
    \delta \mathcal{E}&=\frac{k}{2\pi}\oint d\phi \langle A^+_t,\delta A^+_{\phi}\rangle+\frac{k}{2\pi}\oint d\phi \langle A^-_t,\delta A^-_{\phi}\rangle\,,\\
     \delta \mathcal{L}&=\frac{k}{2\pi}\oint d\phi \langle A^+_\phi,\delta A^+_{\phi}\rangle+\frac{k}{2\pi}\oint d\phi \langle A^-_\phi,\delta A^-_{\phi}\rangle\,.
\end{align}
By making use of the explicit expression of the gauge connection (see appendix \ref{app:GC}), the charges can be directly integrated, obtaining that
\begin{equation}\label{eq:EandJ}
    \mathcal{E}= \frac{k\ell}{2}\left(\mathcal{J^+}+\mathcal{J}^-\right)\,,\qquad
    \mathcal{L}=-\frac{k\ell}{2}\left(\mathcal{J^+}-\mathcal{J}^-\right)\,,
\end{equation}
with $\mathcal{J}^{\pm}$ given in \eqref{eq:Jpm}. In fact, it is reassuring to verify that the zero modes $\mathcal{H}_0$ and $\mathcal{L}_0$ in \eqref{eq:LandH} reproduce the energy and the angular momentum, respectively. 

The conserved charges associated with the Abelian gauge symmetries of the solution are given by $\mathcal{S}^{\pm}=e^{2\alpha^{\pm}}/2$. Nevertheless, the combinations
\begin{equation}\label{eq:MandS}  
\mathcal{M}=\frac{k}{2}\left(\mathcal{S}^++\mathcal{S}^-\right)\,,\qquad
\mathcal{S}=\frac{k\ell}{2}\left(\mathcal{S}^+-\mathcal{S}^-\right)\,,
\end{equation}
admit a clear physical interpretation. They correspond to the rest mass and the spin of the configuration, respectively. In fact, these correspond to the zero modes $\mathcal{M}_0$ and $\mathcal{S}_0$ in \eqref{eq:SandM}, i.e., the central charges in the canonical realization of $\mathfrak{nh}_-$ (see \eqref{eq:Ideal}). Global factors are conveniently chosen with respect to the rotation parameter $a$ so that the relation\footnote{A similar relation between the spin and rest mass of the particle realization of the doubled extended Newton-Hooke symmetries can be found in \cite{Alvarez:2007fw,Horvathy:2010wv}, where the black hole rotation parameter $a$ plays the role of the worldline phase parameter.}
\begin{equation}\label{eq:SaM}
    \mathcal{S}=a \mathcal{M}
\end{equation}
holds. We have also fixed the integration constants such that $\mathcal M$ is positive definite. As stressed in \cite{Aviles:2026qjl}, the bound $a^2\leq \ell^2$ amounts to establishing that the absolute value of the spin is bounded from above by the rest mass of the configuration, namely,
\begin{equation}
    |\mathcal{S}|\leq \ell \mathcal{M}\,.
\end{equation}

Conserved charges are measured with respect to those associated with the NC geometry, which in this case possesses vanishing energy, angular momentum, and spin, but it is endowed with a non-zero rest mass, given by
\begin{equation}\label{eq:NHrestmass}  \mathcal{M}_{\text{NC}}=\frac{k}{2}=\frac{1}{8G}\,. 
\end{equation}
The Newton-Cartan geometry in $(2+1)$-dimensional spacetime is described by the following flat space inverse metric and clock form \cite{Papageorgiou:2010ud}
\begin{equation} g^{\mu\nu}_{\text{NC}}\partial_{\mu}\partial_{\nu}=\partial_r^2+\frac{1}{r^2}\partial_{\phi}^2\,,\qquad \tau^{\text{NC}}=\ell dt\,,
\end{equation}
respectively. This Galilei structure can be readily obtained by switching off all the integration constants of the solution $(\alpha^{\pm}=\beta^{\pm}=\gamma^{\pm}=0)$. The Killing vectors $\xi=\xi^{\mu}\partial_{\mu}$ that generate diffeomorphisms preserving the locally Galilei invariant NC structure 
$( g^{\mu \nu}_{\text{NC}}, \tau^{\text{NC}}_\mu)$ span the Coriolis algebra \cite{Duval:1993pe}: an infinite-dimensional extension of the Galilei algebra. Explicitly, the NC Killing vectors read
\begin{equation}
\xi=T\partial_t+B(t,\phi)\partial_r+\left[Y(t)+\frac{1}{r}\partial_\phi B(t,\phi) \right]\partial_\phi\,,
\end{equation}
where the function $B(t,\phi)$ is subject to the harmonic condition $\partial_{\phi}^2B+B=0$ with an arbitrary dependence in time, $Y(t)$ is also an arbitrary temporal function and $T$ is a constant parameter generating time translations. The Galilei group is recovered by choosing $B=W+bt$, where $W$ generates the spatial translations, while $b$ denotes the Galilei boosts (considering both integration constants from the harmonic condition for each function). Finally, spatial rotations are spanned by a constant parameter $Y$. If we endow the NC geometry with the Abelian gauge fields
\begin{equation}
    \mathrm{m}_{\text{NC}}=\frac{r^2}{2\ell}dt\,,\qquad   \mathrm{s}_{\text{NC}}=\frac{r^2}{2\ell^2}d\phi\,,
\end{equation}
diffeomorphisms must be compensated with an appropriate gauge transformation. In this case, the isometry group becomes the finite-dimensional doubly extended NH group in three dimensions. This also occurs for the flat case \cite{Duval:1993pe}, where the Coriolis group breaks to the extended Bargmann group in 3D (but it acquires two central charges because of the presence of the global $u(1)$ symmetries). Preservation of the dressed NC geometry implies that $Y$ must be constant. Integration functions of time in $B(t,\phi)$, say $B^a(t)$ with $a=1,2$, are completely determined by $\partial_t^2B^a+B^a=0$, whose solution reads $B^a=W^a\cos t+b^a\sin t$. The compensating doubly extended local Galilei algebra element is given by
\begin{equation}
    \epsilon=Y J-\frac{1}{\ell}\epsilon_{ab}\partial_tB^a G^b -\frac{1}{\ell}\left(r\partial_t B+\epsilon_M\right)M-\frac{1}{\ell^2}\left(\frac{r}{2}\partial_{\phi}B+\epsilon_S\right) S\,,
\end{equation}
with $\epsilon_M$ and $\epsilon_S$ arbitrary constants, representing the two global $u(1)$ transformations, which together with the $6$ NH parameters $(T,Y,W^a,b^a)$ form a representation of the doubly extended NH group in 3D. In the case of the solution reported in \cite{Aviles:2026qjl}, the globally defined Killing vectors are only $\partial_t$ and $\partial_\phi$, together with the global $u(1)$ transformations.\footnote{This is in stark contrast with its Carroll counterpart shown in \cite{Aviles:2025ygw}, where the isometries of the AdS$_3$ Carroll cosmological configuration are generated by the infinite-dimensional set of Killing vectors $\Xi(r,\phi)\partial_t$ and $\partial_{\phi}$, with $\Xi(r,\phi)$ arbitrary.}

As noted in \cite{Aviles:2026qjl}, this class of configurations can be seen as frame-rotated dressed Newton-Cartan geometries, possessing a canonical deficit $\delta=2\pi(1-|g|)$, the sign of a spinning particle source at $r=0$. After the coordinate redefinition \cite{Aviles:2026qjl}
\begin{equation}\label{eq:NCcoords}
    \bar{t}=\frac{g}{2}\left[(1+\alpha)\ell t+a\phi\right]\,,\quad \bar{\phi}=g\left(\phi+\frac{at}{\ell}\right)\,,
\end{equation}
the Galilei structures describe a locally flat Galilei spacetime with global identifications $(\bar{t},\bar{\phi})\sim(\bar{t}+ag\pi,\bar{\phi}+2\pi g)$. The dressing, given by the non-trivial $u(1)$ fields $\mathrm{m}$ and $\mathrm{s}$, affects the geometry globally by endowing the NC geometry with non-vanishing energy, angular momentum, and spin.\footnote{In the extremal case $\alpha=0$, this interpretation ceases to be valid, as the redefinition \eqref{eq:NCcoords} becomes non-invertible.} Thus, if we consider $r=0$ as part of the spacetime, these configurations seem to correspond to the Galilei analog of conical defects and excess in the context of
AdS$_3$ gravity \cite{Deser:1983nh}.

Smoothness requires trivial holonomy along a contractible angular cycle $\mathcal{C}$, i.e.,
\begin{equation}\label{eq:HolonomyAngular}
Pe^{\int_{\mathcal{C}}A_{\mu}dx^{\mu}}=e^{2\pi A_{\phi}}=\Gamma_C\,,
\end{equation}
where $\Gamma_C$ is an element in the center of the doubly extended NH group in 3D, by which we are allowed to take the quotient (namely, discrete subgroups acting trivially on the fields). This implies that $\Gamma_C=\pm \mathbb{I}$, depending on the spin structure. By using the matrix representation in Appendix \ref{app:MatrixRepsNHs} (where $\Gamma_C=+\mathbb{I}$), we find that the holonomy condition \eqref{eq:HolonomyAngular} implies that rest mass and spin are given by
\begin{equation}
  \mathcal{M}=\frac{k}{4}\left(m^2+n^2\right)\,,\quad  \mathcal{S}=\frac{k\ell}{4}\left(m^2-n^2\right)\,,
\end{equation}
respectively, with $m$ and $n$ arbitrary integers, namely, they must be  half-integers multiples of the NC rest mass $\mathcal{M}_{\text{NC}}$, while energy $\mathcal{E}$ and angular momentum $\mathcal{J}$ both vanish. It would be interesting to explore the existence of unbroken supersymmetries (if any) in Galilei AdS$_3$ (extended) supergravity, and study whether these configurations correspond to Galilean analogs of BPS states \cite{Knodel:2015byb}, as it occurs in AdS$_3$ supergravity \cite{Coussaert:1993jp,Izquierdo:1994jz}. We will not pursue this question here.

\subsection{G-thermal states: regularity conditions and entropy}

In what follows, we shall adopt the notion introduced in \cite{Bunster:2014mua}, in order to study regularity conditions on the Euclidean solution contained within this set of asymptotic conditions. By doing so, we will explicitly show that only the Euclidean configuration has well-defined thermal properties, thereby defining the G-thermal states. This reinforces the analogy with conical defects and excess of AdS$_3$, where a similar phenomenon occurs.

First, we must prove that the G-thermal states exist (according to \cite{Bunster:2014mua}). To this end, we impose the topology of a solid torus\footnote{The solid torus, parametrized by the Euclidean time $\tilde{\tau}$ and the angular coordinate $\phi$, is assumed to have the fixed ranges  $0\leq \tilde{\tau}<1$ and $0\leq \phi<2\pi$, so that angular circles are not contractible, unlike thermal circles, along $\tilde{\tau}$, which are contractible to a point.} and prove that we can find a non-vanishing entropy associated with this class of configurations.

We must also account for a proper Euclidean continuation of the theory. As shown in appendix \ref{app:Euclidean}, the Euclidean continuation of Galilean AdS$_3$ gravity is a Chern-Simons theory for a doubly extended NH algebra on dS$_3$, or the complex Nappi-Witten algebra (viewed as a real algebra). The Euclidean action principle  $I_E=iI$ (with $I$ the action in \eqref{eq:Action}) is given by
\begin{equation}
    I_E=-2\text{Im}[I_{CS}[A]]\,,
\end{equation}
where $A$ is a complex $\mathfrak{nw}$ one-form gauge connection (see appendix \ref{app:Euclidean}). The solution discussed in the previous section is explicitly endowed with an arbitrary set of chemical potentials, which we determine in terms of the continued global charges by requiring smoothness of the regular solutions. This is implemented by requiring a trivial holonomy along a thermal cycle $\mathcal{C}$, namely,
\begin{equation}\label{eq:Holonomy}
Pe^{\int_{\mathcal{C}}A_{\mu}dx^{\mu}}=e^{\int_0^1A_{\tilde{\tau}}d\tilde{\tau}}=\mathbb{I}\,,
\end{equation}
where the central element is the identity in this case (complex $\mathfrak{nw}$ matrix representation in Appendix \ref{app:MatrixRepNW}).
 We can then compute the entropy for the regular class of Euclidean configurations. We will make use of the entropy formula for Chern-Simons theories \cite{Perez:2012cf,Perez:2013xi,deBoer:2013gz,Bunster:2014mua}, which in this case reads (see appendix \ref{app:Euclidean})
\begin{eqnarray}\label{eq:EntropyCS0}
      S=k\,\text{Im}\left[\langle A_{\tilde{\tau}} A_{\phi}\rangle\right]_{\text{on-shell}}\,,
\end{eqnarray}
with $\tilde{\tau}$ Euclidean time, obtained after the Wick rotation $t=-i\tilde{\tau}$. Now, we need the Euclidean continuation of the solution, which, written in terms of an auxiliary gauge connection $a(\tilde{\tau},\phi)$, goes as follows
\begin{equation}
A(\tilde{\tau},\phi,r)=b(r)^{-1} a(\tilde{\tau},\phi)b(r)+b(r)^{-1}db(r)\,,
\end{equation}
where $b(r)$ captures the entire radial dependence. This group element plays no role in either the holonomy condition \eqref{eq:Holonomy} or the entropy formula \eqref{eq:EntropyCS0}, which are manifestly gauge-invariant. The non-vanishing components of the auxiliary Euclidean gauge connection are given by
\begin{align}
a_{\phi}&=e^{\sigma}\hat{\jmath}+\beta \hat{g}_{1}+\gamma \hat{s}\,,\\
a_{\tilde \tau}&=\mu_{\mathcal{J}}a_{\phi}+e^{\sigma}\mu_{\mathcal{S}}\hat{s}\,,
\end{align}
where $\sigma$, $\beta$, $\gamma$, $\mu_{\mathcal{J}}$ and $\mu_{\mathcal{S}}$ are complex integration constants. The $\mathfrak{nw}$ generators obey the commutation relations (see appendix \ref{app:Euclidean})
\begin{equation}
[\hat{\jmath},\hat{g}_a]=\epsilon_{ab}\hat{g}_b\,,\quad [\hat{g}_a,\hat{g}_b]=\epsilon_{ab}\hat{s}\,.
\end{equation}
The original solution is obtained by applying the \emph{inverse} Wick rotation $t=-i\tilde{\tau}$ together with the prescription shown in appendix \ref{app:Euclidean}, which establishes that $A^+=A$ and $A^-=A^*$. The continuation rule of the integration constants reads
\begin{subequations}\label{eq:RulesFields}
   \begin{align}
    &\alpha^+=\sigma\,, &\alpha^-&=\sigma^*\,,\\
    &\beta^+=-i\beta\,, & \beta^-&=-i\beta^*\,,\\
     &\gamma^+=\gamma\,, & \gamma^-&=\gamma^*\,,
\end{align} 
\end{subequations}
while the chemical potentials are given by
\begin{subequations}\label{eq:RulesCP}
   \begin{align}
    &\mu^+_{\mathcal{J}}=-i\mu_{\mathcal{J}}\,, &\mu^-_{\mathcal{J}}&=-i\mu_{\mathcal{J}}^*\,,\\
    &\mu^+_{\mathcal{S}}=-i\mu_{\mathcal{S}}\,, &\mu^-_{\mathcal{S}}&=-i\mu_{\mathcal{S}}^*\,.
\end{align} 
\end{subequations}

We are now in a position to evaluate the Chern-Simons entropy formula \eqref{eq:EntropyCS0} on the Euclidean continuation of the configuration, which reduces to
\begin{equation}\label{eq:Entropy1}
 S=k\ell\, \text{Im}\left(\mu_{\mathcal{J}}\mathcal{J}+\mu_{\mathcal{S}}\mathcal{S}\right)\,,
\end{equation}
where
\begin{equation}   
\mathcal{J}=e^{\sigma}\gamma+\frac{1}{2}\beta^2\,,\qquad \mathcal{S}=\frac{1}{2}e^{2\sigma}\,.
\end{equation}

In order to implement the regularity condition \eqref{eq:Holonomy}, we make use of the complex $\mathfrak{nw}$ matrix representation in appendix \ref{app:MatrixRepNW}, which requires that
\begin{equation}\label{eq:themus}
    \mu_{\mathcal{J}}=2n\pi e^{-\sigma}\,,\quad \mu_{\mathcal{S}}=-2n\pi\left(e^{\sigma}\gamma+\frac{1}{2}\beta^2\right)e^{-3\sigma}\,,
\end{equation}
where $n$ is an arbitrary integer. Inserting these expressions in \eqref{eq:Entropy1}, and applying the continuation rules in \eqref{eq:RulesFields}, we obtain 
\begin{equation}\label{eq:Sfrombbulk}
S=\frac{\pi k\ell n}{\sqrt{2}} \text{Im} \left[\frac{\mathcal{J}}{\sqrt{\mathcal{S}}}\right]\,.
\end{equation}
We can readily see that the entropy becomes imaginary when one makes use of the continuation rule \eqref{eq:RulesFields}, which implies that 
\begin{equation}
\mathcal{J}^+=\mathcal{J}\,,\quad \mathcal{J}^-=\mathcal{J}^*\,,\quad \mathcal{S}^+=\mathcal{S}\,,\quad \mathcal{S}^-=\mathcal{S}^*\,,
\end{equation}
Thus, the original (non-Euclidean) configurations cannot be considered thermal. This is not an obstruction for the
Euclidean theory itself: Euclidean configurations, whose global charges
$(\mathcal{E}_E,\mathcal{L}_E,\mathcal{M}_E,\mathcal{S}_E)$ below are real, have real
entropy and define the thermal ensemble directly. Thus, the entropy in terms of the Euclidean global charges becomes
\begin{equation}
    S=\pi n\sqrt{\frac{k\ell}{2}}
\text{Im}\left[\frac{\mathcal{E}_E+i\mathcal{L}_E}{\sqrt{\ell\mathcal{M}_E+i\mathcal{S}_E}}\right]\,,
\end{equation}
where $\mathcal{E}_E=\mathcal{E}$, $\mathcal{L}_E=i \mathcal{L}$, $\mathcal{M}_E=\mathcal{M}$ and $\mathcal{S}_E=-i\mathcal{S}$. Euclidean global charges, as functions of the the integration constants of the Euclidean solution in \cite{Aviles:2026qjl}, $a_E=-ia$, $g_E=g$, $A_E=A$, $B_E=B$, are given by 
\begin{subequations}
\begin{align}
\mathcal{E}_E&=\frac{k g_E^2 \ell}{4}\Big[(1+\alpha_E)(2-\alpha_E)A_E+(2+\alpha_E)(1-\alpha_E) B_E\Big]\,,\\
\mathcal{L}_E&=-\frac{a_Ekg_E^2}{4}\Big[(2-\alpha_E) A_E+(2+\alpha_E)B_E\Big]\,,\\
\mathcal{M}_E&=\frac{kg_E^2}{4}\,(1+\alpha_E)\,,\\
\mathcal{S}_E&=\frac{a_Ekg_E^2}{4}(1+\alpha_E)\,,
\end{align}
\end{subequations}
where $\alpha_E=\sqrt{1+a_E^2/\ell^2}$, so that $\mathcal S_E=a_E \mathcal M_E$. We then compute the temperature, angular velocity, and remaining chemical potentials in the micro-canonical ensemble. These are given by 
\begin{subequations}
    \begin{align}
T^{-1}&=\frac{\pi n a_E}{\ell\,\alpha_E g_E\,(1+\alpha_E)}\,,\qquad
\Omega=-\frac{\ell\,(1+\alpha_E)}{a_E}\,,\\
\Phi_M&=\frac{\ell}{\alpha_E}\left[(2-\alpha_E)A_E-\left(\frac{2+\alpha_E}{1+\alpha_E} \right)B_E\right]\,,\\
\Phi_S&=\frac{\ell}{a_E \alpha_E}\Big[(2-\alpha_E) A_E+(\alpha_E-1)(2+\alpha_E) B_E\Big]\,.
\end{align}
\end{subequations}
The entropy and the thermodynamic potentials satisfy the Smarr-like relation
\begin{equation}
\nonumber TS=\mathcal{E}_E-\Omega\,\mathcal{L}_E\,,
\end{equation}
so that Euclidean configurations with positive entropy and positive temperature obey
\begin{equation}
\nonumber \Omega\,\mathcal{L}_E<\mathcal{E}_E\,.
\end{equation}
Since $1<|\Omega|$, the magnitude of the angular momentum turns out to be bounded by the energy, i.e., we have that $|\mathcal{L}_E|<\mathcal{E}_E$ for G-thermal states. We can also verify that the first law of thermodynamics,
\begin{equation}
T\delta S=\delta\mathcal{E}_E-\Omega\delta\mathcal{L}_E-\Phi_{\mathcal{M}}\mathcal{M}_E-\Phi_{\mathcal{S}}\mathcal{S}_E\,,
\end{equation}
holds in the micro-canonical ensemble for this class of Euclidean Galilei configurations.

\subsection{Cardy-like formula for the G-thermal states}

In this subsection, we shall recover the entropy of the G-thermal states from a microscopic counting of states of a hypothetical dual field theory, along the lines of \cite{Strominger:1997eq}. We will assume that the ground state of this sector corresponds to the Euclidean three-dimensional Newton-Cartan geometry (endowed with the gauge fields $\mathrm{m}^{\text{NC}}_E$ and $\mathrm{s}^{\text{NC}}_E$).  We start by noting that under the requirement that the G-thermal geometries be diffeomorphic to the thermal NC geometry (endowed with chemical potentials $\mu^{\text{{\tiny NC}}}_{\mathcal{J}}$ and $\mu^{\text{{\tiny NC}}}_{\mathcal{S}}$), the chemical potentials obey the following map
\begin{equation}\label{eq:diffeo}
    \mu^{\text{{\tiny NC}}}_{\mathcal{J}}=-\frac{4\pi^2}{\mu_{\mathcal{J}}}\,,\qquad
    \mu^{\text{{\tiny NC}}}_{\mathcal{S}}=\frac{4\pi^2 \mu_{\mathcal{S}}}{\mu_{\mathcal{J}}^2}\,,
\end{equation}
which leads to the S-duality
\begin{equation}
  T_{\text{NC}}=\frac{1+\Omega^2}{\pi^2T}\,,
\end{equation}
between high and low temperature regimes. This resembles the duality in the case of the three-dimensional cosmological configurations in the relativistic scenario \cite{Barnich:2012xq,Bagchi:2012xr}.
The map \eqref{eq:diffeo} in turn allows us to establish the invariance of the partition function
$Z\left[\mu_{\mathcal{J}},\mu_{\mathcal{S}}\right]$ of the dual field theory as
\begin{equation}\label{eq:duality}
Z\left[\mu_{\mathcal{J}},\mu_{\mathcal{S}}\right]=Z\left[-\frac{4\pi^2}{\mu_{\mathcal{J}}},\frac{4\pi^2 \mu_{\mathcal{S}}}{\mu_{\mathcal{J}}^2}\right]\,.
\end{equation}
Under the usual requirement of the existence of a gap in the spectrum,\footnote{From the bulk point of view, the gap $\mathcal{M}_E-\mathcal{M}^{\text{NC}}_E>0$ (with $\mathcal{M}^{\text{NC}}_E=k/2$) considers Euclidean configurations  with $g_E^2>2(1+\alpha_E)^{-1}=1-\Omega^{-1}$. This establishes a sort of correspondence for the considered configurations, the slower the rotation (which no necessarily implies less angular momentum), the slower the value of $g_E$. It can also be interpreted in terms of $a_E$, measuring the spin by rest mass unit, so while the higher the spin, the less the magnitude of $g_E$.} the partition function turns out to be dominated at low temperatures by the ground state of the theory with  charges $\tilde{\mathcal{J}}_0$ and $\tilde{\mathcal{S}}_0$, so that by virtue of \eqref{eq:duality}, the partition function in the high-temperature regime is given by
\begin{equation}
Z\left[\mu_{\mathcal{J}},\mu_{\mathcal{S}}\right]=e^{8\pi^3 \text{Im}\left[\frac{\tilde{\mathcal{J}}_0}{\mu_{\mathcal{J}}}-\frac{\mu_{\mathcal{S}}\tilde{\mathcal{S}}_0}{\mu_{\mathcal{J}}}\right]}\,. 
\end{equation}
Therefore, the asymptotic growth of states is described by the following Galilei version of the Cardy formula
\begin{equation}\label{eq:Cardy}
S=\pm 4\pi^2\, \text{Im}\left[\tilde{\mathcal{J}}\sqrt{\frac{\tilde{\mathcal{S}}_0}{\tilde{\mathcal{S}}}}
+\tilde{\mathcal{J}}_0\sqrt{\frac{\tilde{\mathcal{S}}}{\tilde{\mathcal{S}}_0}}\right]\,.
\end{equation}
The ground state, fixed by the invariance under the wedge algebra, the complex $\mathfrak{nw}$ (in analogy with $L_0 = -c/24$ in CFT$_2$) is the Euclidean NC geometry, with $\tilde{\mathcal{J}}_0=0$ and $\tilde{\mathcal{S}}_0=c/4\pi$, where $c\equiv k\,\ell/2$ is the central charge in \eqref{eq:JwithScomm}. Thus, replacing
\begin{equation}
\tilde{\mathcal{J}}=\frac{k\ell}{4\pi}\mathcal{J}\,,\qquad    \tilde{\mathcal{S}}=\frac{k\ell}{4\pi}\mathcal{S}\,,    
\end{equation}
into \eqref{eq:Cardy}, we finally obtain (choosing the positive branch) that 
\begin{equation}\label{eq:EntropyCS}
    S=\frac{\pi k \ell}{\sqrt{2}}\text{Im}\left[\frac{\mathcal{J}}{\sqrt{\mathcal{S}}}\right]\,,
\end{equation}
in full agreement with the bulk computation in \eqref{eq:Sfrombbulk} by means of the Chern-Simons formula (for $n=1$). Note that the saddle point of the Legendre transform (along the lines of the derivation of the Cardy formula \cite{Cardy:1986ie})
\begin{equation}    
\mu^{\text{sp}}_{\mathcal{J}}=\pm 2\pi \sqrt{\frac{\tilde{\mathcal{S}}_{0}}{\tilde{\mathcal{S}}}}\,,\qquad \mu^{\text{sp}}_{\mathcal{S}}=\mu^{\text{sp}}_{\mathcal J}\left(\frac{\tilde{\mathcal S}\tilde{\mathcal J}_0-\tilde{\mathcal J}\tilde{\mathcal S}_0}{2\tilde{\mathcal S}\tilde{\mathcal S}_0}\right)\,,
\end{equation}
reproduces exactly the value of the chemical potentials \eqref{eq:themus} satisfying the thermal holonomy condition with $n=\pm1$ with the Euclidean NC geometry as the ground state.
The form of the Galilei-Cardy formula \eqref{eq:Cardy} resembles two copies of the asymptotic growth of states for BMS field theories \cite{Barnich:2012xq,Bagchi:2012xr}, as expected from the duality relation between the chemical potentials \eqref{eq:diffeo}. It can be also thought of as two copies of a dual field theory invariant under the infinite-dimensional extension of the Maxwell algebra, the symmetry structure governing the boundary dynamics of Galilei AdS$_3$ gravity.

\section{Concluding remarks}\label{sec:Endings}

We have studied the asymptotic structure of the non-relativistic limit of AdS$_3$ gravity. First, we proposed boundary conditions preserved by an infinite-dimensional extension of the doubly extended Newton-Hooke algebra in three dimensions. The latter turns out to be isomorphic to the direct sum of two copies of the infinite-dimensional extension of the Maxwell algebra in 3D \cite{Caroca:2017onr}, which can be understood as an infinite-dimensional extension of the Nappi-Witten algebra as well. We have also shown that this set of boundary conditions contains the recently introduced dressed NC geometries \cite{Aviles:2026qjl}. Thermal properties of the Euclidean configurations were explored by taking advantage of the Euclidean continuation of the gauge theoretical description of Galilean gravity in 3D (here constructed). We computed the entropy of the Euclidean solution in two different ways. First, by making use of the Chern-Simons entropy formula \cite{Perez:2012cf,Perez:2013xi,deBoer:2013gz,Bunster:2014mua}, under suitable regularity requirements, based on the assumption of a solid torus topology. Then, by a holographic computation, through an appropriate Galilei version of the so-called Cardy formula. 

The understanding of the asymptotic structure of the theory, the existence of dressed NC geometries and G-thermal configurations allow us to address a diversity of interesting questions in the context of non-Lorentzian geometry and holography. One can explore, for instance, the boundary theories governing the asymptotic dynamics of the non-relativistic limit of gravity in 3D, following \cite{Coussaert:1995zp}. One could expect to obtain, under a suitable Hamiltonian reduction, a dual field theory invariant under (two copies of) the infinite-dimensional extension of the Maxwell algebra. In this sense, exploring the characters of this infinite-dimensional group and their relation to the one-loop partition function of Galilei AdS$_3$ gravity, along the lines of \cite{Maloney:2007ud,Barnich:2015mui}, are certainly interesting endeavors. 

Natural prospects associated with these findings include the search for possible relativistic gravitational ancestors satisfying suitable extensions of the standard asymptotic conditions in three-dimensional Einstein gravity \cite{Brown:1986nw,Compere:2013bya,Troessaert:2013fma,Avery:2013dja,Afshar:2016wfy,Grumiller:2016pqb,Afshar:2016kjj,Detournay:2016sfv,Grumiller:2017sjh,Campoleoni:2022wmf,Ciambelli:2023ott,Lara:2026rat}. The existence of globally defined asymptotic Killing spinors in the context of non-relativistic supergravity \cite{Bergshoeff:2016lwr}, Galilei BPS states \cite{Knodel:2015byb}, its relation to extremal configurations and studying supersymmetric bounds for the global charges that lead to positivity theorems \cite{Deser:1977hu,Schon:1979rg,Witten:1981mf} are all exciting topics worth to be explored. 

\acknowledgments

We thank Marcela Cárdenas, Joaquim Gomis, Luis Guajardo, Matthias Harksen, Kristiansen Lara, Sucheta Majumdar, Niels Obers, David Tempo, Ricardo Troncoso, Stefan Vandoren and Huaxuan Zeng for useful comments and many interesting discussions over the years. We are pleased to thank Hernán González and Daniel Grumiller for discussions in the early stages of this work. O.F. is grateful to Perimeter Institute for kind hospitality
while this article was completed. D.H. acknowledges support from the Icelandic Research Fund Grant 228952-053 and the University of Iceland Research Fund. The work of D.H. was also supported by the European Union’s Horizon Europe research and innovation program under Marie Sk\l odowska-Curie Grant Agreement No. 101210016. Nordita is supported in part by NordForsk. This research has been partially supported by ANID through the Fondecyt grants N° 11251195, 3230633, 11261098 and SIA grant N° 85220027.

\appendix

\section{Dressed Newton-Cartan gauge connection}\label{app:GC}

In this appendix, we will show how to obtain an explicit expression for the dressed Newton-Cartan gauge connection in the doubled extended Newton-Hooke ($\mathfrak{nh}_-$) basis $\{H,J, P_a, G_a, M,S \}$. In order to do this, we recall the change of basis realizing the isomorphism of $\mathfrak{nh}_-$ with two copies of the Nappi-Witten algebra ($\mathfrak{nw}$) (with generators $\{\jmath^{\pm}, g^{\pm}_{\pm 1}, s^\pm \}$):
\begin{subequations}
\begin{align}
\jmath^{\pm} & =\frac{1}{2}\left(J\pm\ell H\right)\,, \qquad \quad s^{\pm}  =\frac{1}{2}\left(S\pm\ell M\right)\,,\\
g_{1}^{\pm} & =\frac{1}{2}\left(G_{1}\pm\ell P_{1}\right)\,, \qquad  g_{-1}^{\pm}  =\frac{1}{2}\left(G_{2}\pm\ell P_{2}\right)\,.
\end{align}
\end{subequations}
Thus, considering that $A_{\text{NH}}=A^{+}+A^{-}$, with $A_{\text{NH}}$ given in \eqref{eq:GC-NH} and
\begin{equation}
    A^{\pm}=\omega^{\pm}\jmath^{\pm} + \omega_1^{\pm} g_{1}^{\pm}+\omega_{-1}^{\pm} g_{-1}^{\pm}+m^{\pm}s^{\pm}\,,
\end{equation}
we obtain the following expressions for the fields in the $\mathfrak{nh}_-$ basis in terms of the ones in the $\mathfrak{nw}$ basis
\begin{subequations}\label{eq:relationgaugefieldsNP}
\begin{eqnarray}
\tau &=& \frac{\ell}{2}\, \left(\omega^+ - \omega^- \right)\,, \hspace{1cm} \omega =\frac{1}{2}\, \left(\omega^+ + \omega^- \right)\\
e^{1} &=& \frac{\ell}{2}\, \left(\omega_1^+ - \omega_1^- \right)\,, \hspace{1cm} e^{2} = \frac{\ell}{2}\, \left(\omega_{-1}^{+} - \omega_{-1}^{-} \right)\,,\\ 
\omega^{1} &=& \frac{1}{2}\, \left(\omega_1^+ + \omega_1^- \right)\,, \hspace{1cm} \omega^{2} = \frac{1}{2}\, \left(\omega_{-1}^{-} + \omega_{-1}^{+} \right)\,,\\
\mathrm{m} &=& \frac{\ell}{2}\, \left(m^+ - m^- \right)\,, \hspace{1cm} \mathrm{s} = \frac{1}{2}\, \left(m^+ + m^- \right)\,.
\end{eqnarray}
\end{subequations}
Explicit expressions for the dressed NC gauge connections in both copies (of $\mathfrak{nw}$) are obtained directly from \eqref{eq:Apmradial} with the help of \eqref{eq:groupelementpm} and \eqref{eq:functionsgroupelementpm}. The components of the right $\mathfrak{nw}$ copy are then given by
\begin{align}
A_t^+ &= e^{\alpha^+} \mu_{\mathcal{J}}^+ \jmath^+ - \frac{2 e^{2\alpha^+}}{e^{\alpha^+} + e^{\alpha^-}} \mu_{\mathcal{J}}^+ \frac{r}{\ell} \, g_1^+ + e^{\alpha^+} \mu_{\mathcal{S}}^+ s^+ \nonumber\\
&\quad + \mu_{\mathcal{J}}^+ \left[ \gamma^+ - \beta^+ \left(\frac{2 e^{\alpha^+}}{e^{\alpha^+} + e^{\alpha^-}} \frac{r}{\ell} + \beta^+ e^{-\alpha^+}\right) + \frac{1}{2} e^{\alpha^+} \left(\frac{2 e^{\alpha^+}}{e^{\alpha^+} + e^{\alpha^-}} \frac{r}{\ell} + \beta^+ e^{-\alpha^+}\right)^2 \right] s^+\,,\\
A_r^+& = \frac{2 e^{\alpha^+}}{(e^{\alpha^+} + e^{\alpha^-})\ell} \, g_{-1}^+\,,\\
A_\phi^+ &= e^{\alpha^+} \jmath^+ - \frac{2 e^{2\alpha^+}}{e^{\alpha^+} + e^{\alpha^-}} \frac{r}{\ell} \, g_1^+ \nonumber\\
&\quad + \left[ \gamma^+ - \beta^+ \left(\frac{2 e^{\alpha^+}}{e^{\alpha^+} + e^{\alpha^-}} \frac{r}{\ell} + \beta^+ e^{-\alpha^+}\right) + \frac{1}{2} e^{\alpha^+} \left(\frac{2 e^{\alpha^+}}{e^{\alpha^+} + e^{\alpha^-}} \frac{r}{\ell} + \beta^+ e^{-\alpha^+}\right)^2 \right] s^+\,,
\end{align}
while the ones of the left $\mathfrak{nw}$ copy read
\begin{align}
 \nonumber A_t^- &= e^{\alpha^-} \mu_{\mathcal{J}}^- \jmath^- + \frac{2 e^{2\alpha^-}}{e^{\alpha^+} + e^{\alpha^-}} \mu_{\mathcal{J}}^- \frac{r}{\ell} \, g_1^- + e^{\alpha^-} \mu_{\mathcal{S}}^- s^- \\
&\quad + \mu_{\mathcal{J}}^- \left[ \gamma^- - \frac{1}{2} (\beta^-)^2 e^{-\alpha^-} + \frac{2 e^{3\alpha^-}}{(e^{\alpha^+} + e^{\alpha^-})^2} \frac{r^2}{\ell^2} \right] s^-\,,\\
A_r^- &= -\frac{2 e^{\alpha^-}}{(e^{\alpha^+} + e^{\alpha^-})\ell} \, g_{-1}^- + \frac{2 \beta^-}{(e^{\alpha^+} + e^{\alpha^-})\ell} \, s^-\,,\\
A_\phi^- &= e^{\alpha^-} \jmath^- + \frac{2 e^{2\alpha^-}}{e^{\alpha^+} + e^{\alpha^-}} \frac{r}{\ell} \, g_1^- + \left[ \gamma^- - \frac{1}{2} (\beta^-)^2 e^{-\alpha^-} + \frac{2 e^{3\alpha^-}}{(e^{\alpha^+} + e^{\alpha^-})^2} \frac{r^2}{\ell^2} \right] s^-\,.
\end{align}

The components associated with the one-form gauge field $\mathrm{m}=\mathrm{m}_{\mu}dx^{\mu}$ (related to the rest mass $M$) are given by
\begin{subequations}\label{eq:m}
 \begin{align}
\mathrm{m}_{t} & =\frac{\left(e^{3\alpha^{+}}\mu_{\mathcal{J}}^{+}-e^{3\alpha^{-}}\mu_{\mathcal{J}}^{-}\right)}{\left(e^{\alpha^{+}}+e^{\alpha^{-}}\right)^{2}}\frac{r^{2}}{\ell}\nonumber \\
 & \quad+\frac{\ell}{2}\left(\gamma^{+}-\frac{1}{2}e^{-\alpha^{+}}\beta_{+}^{2}\right)\mu_{\mathcal{J}}^{+}-\frac{\ell}{2}\left(\gamma^{-}-\frac{1}{2}e^{-\alpha^{-}}\beta_{-}^{2}\right)\mu_{\mathcal{J}}^{-}+\frac{\ell}{2}\left(e^{\alpha^{+}}\mu_{\mathcal{S}}^{+}-e^{\alpha^{-}}\mu_{\mathcal{S}}^{-}\right)\,,\\
\mathrm{m}_{r} & =-\frac{\beta^{-}}{e^{\alpha^{+}}+e^{\alpha^{-}}}\,,\\
\mathrm{m}_{\phi} & =\frac{\left(e^{3\alpha^{+}}-e^{3\alpha^{-}}\right)}{\left(e^{\alpha^{+}}+e^{\alpha^{-}}\right)^{2}}\frac{r^{2}}{\ell}+\frac{\ell}{2}\left(\gamma^{+}-\frac{1}{2}e^{-\alpha^{+}}\beta_{+}^{2}\right)-\frac{\ell}{2}\left(\gamma^{-}-\frac{1}{2}e^{-\alpha^{-}}\beta_{-}^{2}\right)\,,\label{eq:mphi}
\end{align}   
\end{subequations}
while the ones of the Abelian gauge field $\mathrm{s}=\mathrm{s}_{\mu}dx^{\mu}$ (related to the spin $S$) read
\begin{subequations}\label{eq:s}
 \begin{align}
\mathrm{s}_{t} & =\frac{\left(e^{3\alpha^{+}}\mu_{\mathcal{J}}^{+}+e^{3\alpha^{-}}\mu_{\mathcal{J}}^{-}\right)}{\left(e^{\alpha^{+}}+e^{\alpha^{-}}\right)^{2}}\frac{r^{2}}{\ell^2}\nonumber \\
 & \quad+\frac{1}{2}\left(\gamma^{+}-\frac{1}{2}e^{-\alpha^{+}}\beta_{+}^{2}\right)\mu_{\mathcal{J}}^{+}+\frac{1}{2}\left(\gamma^{-}-\frac{1}{2}e^{-\alpha^{-}}\beta_{-}^{2}\right)\mu_{\mathcal{J}}^{-}+\frac{1}{2}\left(e^{\alpha^{+}}\mu_{\mathcal{S}}^{+}+e^{\alpha^{-}}\mu_{\mathcal{S}}^{-}\right)\,,\\
\mathrm{s}_{r} & =\frac{\beta^{-}}{\ell\left(e^{\alpha^{+}}+e^{\alpha^{-}}\right)}\,,\\
\mathrm{s}_{\phi} & =\frac{\left(e^{3\alpha^{+}}+e^{3\alpha^{-}}\right)}{\left(e^{\alpha^{+}}+e^{\alpha^{-}}\right)^{2}}\frac{r^{2}}{\ell^2}+\frac{1}{2}\left(\gamma^{+}-\frac{1}{2}e^{-\alpha^{+}}\beta_{+}^{2}\right)+\frac{1}{2}\left(\gamma^{-}-\frac{1}{2}e^{-\alpha^{-}}\beta_{-}^{2}\right)\,.\label{eq:sphi}
\end{align}   
\end{subequations}

\section{Non-relativistic limit of $so(2,2)\oplus u(1)\oplus u(1)$}\label{app:NRlimit}
The doubled extended Newton-Hooke algebra in 3D can be obtained through an Inönü-Wigner contraction process applied to the direct sum of the three-dimensional Anti-de Sitter algebra $so(2,2)$ and two $U(1)$ generators, say, $M$ and $S$. The $so(2,2)$ algebra reads\footnote{Capital Roman-type indices $\mathrm{A,B},\dots$ run from 0 to 2, where 1 and 2 are denoted by the lowercase indices $a,b,\dots$, which run from 1 to 2, as in the bulk of the paper.}
\begin{equation}
[\mathrm{J}_{\mathrm{A}},\mathrm{J}_{\mathrm{B}}]=\eta^{\mathrm{C}\mathrm{D}}\epsilon_{\mathrm{A}\mathrm{B}\mathrm{C}}\mathrm{J}_\mathrm{D}\,,\quad [\mathrm{J}_{\mathrm{A}},\mathrm{P}_{\mathrm{B}}]=\eta^{\mathrm{C}\mathrm{D}}\epsilon_{\mathrm{A}\mathrm{B}\mathrm{C}}\mathrm{P}_\mathrm{D}\,,\quad [\mathrm{P}_{\mathrm{A}},\mathrm{P}_{\mathrm{B}}]=\frac{1}{l^2}\eta^{\mathrm{C}\mathrm{D}}\epsilon_{\mathrm{A}\mathrm{B}\mathrm{C}}\mathrm{J}_\mathrm{D}\,,
\end{equation}
where $\mathrm{J_A}$ generates the homogeneous three-dimensional Lorentz transformations and $\mathrm{P_A}$ the AdS$_3$ translations. The AdS radius is denoted by $l$ and $\eta_{\mathrm{AB}}$ is the three-dimensional diagonal Minkowski metric with the mostly plus convention. The contraction process begins by performing the redefinitions
\begin{equation}\label{eq:change}
\mathrm{J}_{\mathrm{A}}=\left(J+\omega^2 S,\omega G_a\right)\,,\quad \mathrm{P}_{\mathrm{A}}=\left(\frac{H}{\omega}-\omega M,P_a\right)\,,\quad l=\omega \ell,
\end{equation}
and then taking the limit $\omega\rightarrow \infty$ \cite{Alvarez:2007fw}. One directly obtains the three-dimensional doubled extended Newton-Hooke algebra in \eqref{Eq:extNHalgebra}.

The isomorphism between $so(2,2)$ and two chiral copies of the $sl(2,R)$ algebra is explicitly implemented through the change of basis
\begin{equation}
    \mathrm{j^{\pm}_A}=\frac{1}{2}\left(\mathrm{J_A}\pm l\, \mathrm{P_A}\right)\,,
\end{equation}
where $sl(2,R)$ reads
\begin{equation}
[\mathrm{j^{\pm}_A},\mathrm{j^{\pm}_B}]=\eta^{\mathrm{CD}}\epsilon_{\mathrm{ABC}}\mathrm{j^{\pm}_D}\,.
\end{equation}
Thus, one could also implement this contraction readily on the direct sum $sl(2,R)\oplus u(1)$. This by the change of basis
\begin{equation}
\mathrm{j^{\pm}_A}=\left(\jmath^{\pm}+\omega^2 s^{\pm},\omega g^{\pm}_a\right)\,,
\end{equation}
and the contraction $\omega\rightarrow \infty$ (on both copies), yielding the Nappi-Witten algebra
\begin{equation}\label{eq:standardNW}
[\jmath^{\pm},g^{\pm}_a]=\epsilon_{ab}g^{\pm}_b\,,\quad [g^{\pm}_a,g^{\pm}_b]=-\epsilon_{ab}s^{\pm}\,.
\end{equation}
The Nappi-Witten algebra takes the useful form \eqref{eq:LorentzianNW} by relabelling the generators as $g_1=g_{+1}$ and $g_2=g_{-1}$ (in both copies).

\section{Euclidean continuation} \label{app:Euclidean}

The Euclidean continuation is obtained by performing the so-called Wick rotation $t=-i \tilde{\tau}$ and taking the Euclidean time $\tilde{\tau}$ to be real. The Euclidean action $I_E$ is defined as
\begin{equation}
    I_E=iI\,,
\end{equation}
where $I$ is the non-continued Galilean action written in \eqref{eq:Action}. This definition is consistent with the following continuation rules for the fields
\begin{equation}\label{eq:EuclideanContinuation}
    \tau_E=-i \tau\,,\quad e^a_E=e^a\,,\quad \mathrm{m}_E=-i \mathrm{m}\,,\quad \omega_E= \omega\,,\quad \omega^a_E=i\omega^a\,,\quad \mathrm{s}_E=\mathrm{s}\,.
\end{equation}
Thus, the Euclidean action explicitly reads
\begin{equation}
I_E = -\frac{k}{4\pi}\int \left( 2 \mathrm{m}_E d\omega_E + 2 \mathrm{s}_E d\tau_E + 2 e_E^a d\omega^E_{a}
    + 2 \epsilon_{ab} \omega_E \omega_E^a\, e_E^b
    + \epsilon_{ab} \tau_E \omega_E^a \omega_E^b
    - \frac{1}{\ell^2} \epsilon_{ab} \tau_E e_E^a e_E^b \right)\,.
\end{equation}

The Euclidean continued theory is also a Chern-Simons theory, but with gauge group determined by the doubled extended Newton-Hooke algebra on the three-dimensional de Sitter space $\mathfrak{nh}_+$. The field content can be arranged in the following gauge connection
\begin{equation}\label{eq:EuclideanA}
    \tilde{A}=e^a_E \tilde{P}_a +\tau_E \tilde{H}+\omega_E \tilde{J} +\omega^a_E \tilde{G}_a+\mathrm{m}_E \tilde{M}+\mathrm{s}_E \tilde{S}\,,
\end{equation}
where
\begin{subequations}\label{Eq:EuclideanNH}
\begin{align}
\big[\tilde{J},\tilde{P}_{a}\big]  &=\epsilon_{ab}\tilde{P}_{b}\,,&  \big[\tilde{J},\tilde{G}_{a}\big]&=\epsilon_{ab}\tilde{G}_{b}\,, &\big[\tilde{H},\tilde{G}_{a}\big]&=\epsilon_{ab}\tilde{P}_{b}\,,\\
[\tilde{G}_{a}\tilde{P}_{b}\big]&=\epsilon_{ab}\tilde{M}\,,&    \big[\tilde{G}_{a},\tilde{G}_{b}\big]  &=\epsilon_{ab}\tilde{S}\,,&&\\ 
\big[\tilde{P}_{a},\tilde{P}_{b}\big] &=-\frac{1}{\ell^{2}}\epsilon_{ab}\tilde{S}\,, &\big[\tilde{H},\tilde{P}_{a}\big]&=-\frac{1}{\ell^{2}}\epsilon_{ab}\tilde{G}_{b}\,.&&
\end{align}
\end{subequations}
The subalgebra generated by the set $\tilde{J}_A=\{\tilde{J},\tilde{G}_a,\tilde{S}\}$ is isomorphic to the Nappi-Witten algebra, and it is extended to $\mathfrak{nh}_+$ by the subset $\tilde{P}_A=\{\tilde{H},\tilde{P}_a,\tilde{M}\}$. The non-vanishing components of the non-degenerate invariant bilinear product are chosen to be
\begin{equation}
\langle \tilde{J}, \tilde{M} \rangle =\langle \tilde{H}, \tilde{S} \rangle=-1\,,\quad \langle \tilde{G}_a , \tilde{P}_b \rangle =-\delta_{ab}\,.
\end{equation}

This continuation for the fields induces the following continuation for the generators
\begin{equation}
\tilde{P}_a=P_a\,,\qquad \tilde{H}=iH\,,\qquad \tilde{J}=J\,,\qquad
\tilde{G}_a=-iG_a\,,\qquad \tilde{M}=iM\,,\qquad \tilde{S}=S\,,
\end{equation}
so that the continuation rule between the (Euclidean) $\mathfrak{nh}_{+}$ gauge connection, and the (non-Euclidean) one for $\mathfrak{nh}_-$, is simply given by
\begin{equation}
    \tilde{A}=A\,.
\end{equation}

It is reassuring to verify that the Euclidean continuation of the non-relativistic theory can also be obtained as the non-relativistic limit of the Euclidean relativistic theory. Thus, if we consider the Chern-Simons theory for the doubled extended de Sitter group in three dimensions $SO(3,1)\otimes U(1)^2$ (see e.g. \cite{Witten:1988hc,Witten:1989sx,Witten:1989ip}), whose algebra reads
\begin{equation}
[\tilde{\mathrm{J}}_{\mathrm{A}},\tilde{\mathrm{J}}_{\mathrm{B}}]=\delta^{\mathrm{C}\mathrm{D}}\epsilon_{\mathrm{A}\mathrm{B}\mathrm{C}}\tilde{\mathrm{J}}_\mathrm{D}\,,\quad [\tilde{\mathrm{J}}_{\mathrm{A}},\tilde{\mathrm{P}}_{\mathrm{B}}]=\delta^{\mathrm{C}\mathrm{D}}\epsilon_{\mathrm{A}\mathrm{B}\mathrm{C}}\tilde{\mathrm{P}}_\mathrm{D}\,,\quad [\tilde{\mathrm{P}}_{\mathrm{A}},\tilde{\mathrm{P}}_{\mathrm{B}}]=-\frac{1}{l^2}\delta^{\mathrm{C}\mathrm{D}}\epsilon_{\mathrm{A}\mathrm{B}\mathrm{C}}\tilde{\mathrm{J}}_\mathrm{D}\,,
\end{equation}
with $\delta_{\mathrm{A,B}}$ the three-dimensional Kronecker delta, we can readily obtain the algebra in \eqref{Eq:EuclideanNH}, by taking the change of basis
\begin{equation}\label{eq:changeE}
\tilde{\mathrm{J}}_{\mathrm{A}}=\left(\tilde{J}+\omega^2 \tilde{S},\omega \tilde{G}_a\right)\,,\quad \tilde{\mathrm{P}}_{\mathrm{A}}=\left(\frac{\tilde{H}}{\omega}-\omega \tilde{M},\tilde{P}_a\right)\,,\quad l=\omega \ell\,,
\end{equation}
and performing the limit $\omega\rightarrow \infty$.\newline

It is worth noticing that the 8-dimensional algebra $\mathfrak{nh}_+$ in \eqref{Eq:EuclideanNH} turns out to be isomorphic to the complex Nappi-Witten algebra viewed as a real algebra (which is also 8-dimensional). This isomorphism is implemented by making use of the following complex Nappi-Witten bases
\begin{equation}\label{eq:basisH4}
\left(\hat{J}_A,\hat{P}_A=\frac{i}{\ell}\hat{J}_A\right)\quad \text{and} \quad \left(\hat{J}_A,\hat{P}_A=-\frac{i}{\ell}\hat{J}_A\right)\,,
\end{equation}
with $\hat{J}_A=(\hat{\jmath},\hat{g}_a,\hat{s})$ fulfilling the commutator relations of the Nappi-Witten algebra
\begin{equation}\label{eq:ENW}
[\hat{\jmath},\hat{g}_a]=\epsilon_{ab}\hat{g}_b\,,\quad [\hat{g}_a,\hat{g}_b]=\epsilon_{ab}\hat{s}\,.
\end{equation}
In fact, the generators $\hat{J}_A$ and $\hat{P}_A$ in both bases \eqref{eq:basisH4} satisfy the algebra of $\tilde{J}_A$ and $\tilde{P}_A$ in \eqref{Eq:EuclideanNH}. Along the lines of \cite{Bunster:2014mua}, we can put both bases on equal footing by the following linearly independent realization for the generators $\tilde{J}_A$ and $\tilde{P}_A$
\begin{equation}
    \tilde{J}_A=
    \begin{pmatrix}
    \hat{J}_A&0\\
    0&\hat{J}_A
    \end{pmatrix}\,,\quad 
    \tilde{P}_A=
    \begin{pmatrix}
    \frac{i}{\ell}\hat{J}_A&0\\
    0&-\frac{i}{\ell}\hat{J}_A
    \end{pmatrix}\,.
\end{equation}
Then, the Euclidean gauge connection in \eqref{eq:EuclideanA} can be rewritten as\footnote{We could deal with a complex representation for the $\mathfrak{nw}$ generators $\hat{J}_A$, as the one in appendix \ref{app:MatrixRepNW}, so we assume that the complex conjugation $\hat{J}_A\rightarrow \hat{J}_A^*$ (without transposing) preserves the commutators of the Lie algebra.} 
\begin{equation}
    \tilde{A}=
    \begin{pmatrix}
    A&0\\
    0&A^*
    \end{pmatrix}\,,
\end{equation}
up to an automorphism of the Lie algebra in the second block, where
\begin{equation}\label{eq:complexA}
    A=\left(W_E^A+\frac{i}{\ell}E_E^A\right)\hat{J}_A\,,
\end{equation}
with 
\begin{equation}
    W^A_E=\{\omega_E,\omega^a_E,\mathrm{s}_E\}\qquad \text{and} \qquad E^A_E=\{\tau_E,e^a_E,\mathrm{m}_E\}\,.
\end{equation}
In fact, from the Euclidean continuation rules in \eqref{eq:EuclideanContinuation}, we obtain that
\begin{align}
    A^{+0}&=A^0\,,&& A^{+a}=-iA^a\,, &&A^{+3}=A^3\,,\\
    A^{-0}&=(A^0)^*\,,&& A^{-a}=-i(A^a)^*\,, && A^{-3}=(A^3)^*\,.
\end{align}
with
\begin{equation}
    A=A^A\hat{J}_A\,,\quad A^{\pm}=A^{\pm A} J^{\pm}_A\,,
\end{equation}
where $\hat{J}_A$ satisfy the Nappi-Witten algebra in \eqref{eq:ENW}, while  ${J}^{\pm}_A=(\jmath^{\pm},{g}^{\pm}_a,{s}^{\pm})$ obey the one in \eqref{eq:standardNW}. Both copies of the Nappi-Witten algebras are related to the complex representation by the maps\footnote{The map used in \eqref{eq:amleftcopy} to retrieve the left copy is actually the $\mathfrak{nw}$ automorphism $(\hat{\jmath},\hat{g}_a,\hat{s})\rightarrow (\hat{\jmath},\epsilon_{ab}\hat{g}_b,\hat{s})$.}
\begin{align}
    \jmath^+&=\hat{\jmath}\,,\quad g^+_a=i\hat{g}_a\,,\quad s^+=\hat{s}\,,\\
    \jmath^-&=\hat{\jmath}\,,\quad g^-_a=i\epsilon_{ab}\hat{g}_b\,,\quad s^-=\hat{s}\,.\label{eq:amleftcopy}
\end{align}
In consequence, the Euclidean continuation rule dictates that both chiral Nappi-Witten connections $A^{\pm}$ merge into a single complex gauge connection $A$ \eqref{eq:complexA} according to the following relations
\begin{equation}
    A^{+}=A\,,\quad A^{-}=A^*\,.
\end{equation}
The Euclidean action $I_E$ is obtained by replacing the previous relations in \eqref{eq:CSforms}. One then obtains that
\begin{eqnarray}
    I_E=i\left(I_{CS}[A^+]+I_{CS}[A^-]\right)=-2\text{Im}\left[I_{CS}[A]\right]\,,
\end{eqnarray}
where $I_{CS}[A]$ is the Chern-Simons form for the complex Nappi-Witten connection $A$, whose non-degenerate invariant bilinear product reads
\begin{equation}
\langle \hat{\jmath},\hat{s}\rangle_E=\frac{\ell}{2}\,,\quad\langle \hat{g}_{a},\hat{g}_{b}\rangle_E=\frac{\ell}{2}\,\delta_{ab}\,.
\end{equation}
Note that we have considered the non-Euclidean $\mathfrak{nw}$ pairings are related to the Euclidean one as $\langle\,,\,\rangle_{\pm}=\pm\langle\, ,\,\rangle_E$.

\section{Holonomy conditions in the $\mathfrak{nh}_+$ basis}\label{app:holonmyconditions}

 The Euclidean action principle  can be alternatively written as
\begin{equation}
    I_E=I_{CS}[\tilde{A}]\,,
\end{equation}
where $\tilde{A}$ is a $\mathfrak{nh}_{+}$ gauge connection (see appendix \ref{app:Euclidean}).
 We can then compute the entropy by means of the formula
\begin{eqnarray}\label{eq:Entropy}
    S=-\frac{k}{4\pi}\int d\tilde{\tau}\,d\phi\,\big\langle\tilde{a}_{\tilde{\tau}},\tilde{a}_\phi\big\rangle_{\text{on-shell}}\,,
\end{eqnarray}
The non-vanishing components of the auxiliary Euclidean gauge connection are given by
\begin{align}
\tilde{a}_{\phi} 
=& \mathcal A\tilde M+ \mathcal B\tilde H+\mathcal{C}\tilde J+\mathcal D\tilde S\,,\\
\tilde{a}_{\tilde{\tau}} 
=&\left(\tilde\mu_J{\mathcal C}-\frac{1}{\ell^2}\tilde\mu_H{\mathcal B}\right)\tilde J
+\left(\tilde\mu_J{\mathcal B}+\tilde\mu_H{\mathcal C}\right)\tilde H\\
 &+\left(\tilde\mu_J{\mathcal D}-\frac{1}{\ell^2}\tilde\mu_H {\mathcal A}+\tilde\mu_S {\mathcal C}-\frac{1}{\ell^2}\tilde\mu_M {\mathcal B}\right)\tilde S\\
 &+\left(\tilde\mu_J {\mathcal A}+\tilde\mu_H {\mathcal D}+\tilde\mu_S {\mathcal B}+\tilde\mu_M {\mathcal C}\right)\tilde M\,,
\end{align}
where $(\mathcal A,\mathcal B,\mathcal C,\mathcal D )$ and $(\tilde \mu_J,\tilde \mu_H,\tilde \mu_M, \tilde \mu_S )$   are complex integration constants. The $\mathfrak{nh}_+$ generators obey the commutation relations in \eqref{Eq:EuclideanNH}.
One can verify that the original solution is obtained by applying the inverse Wick rotation $t=-i\tilde{\tau}$ together with the following continuation rule for the integration constants 
\begin{subequations}\label{eq:rule1A}
    \begin{align}
{\mathcal A} &= -i\ell\left[\frac12\left(\gamma^+-\gamma^-\right)-\frac14\left(\beta^+\right)^2e^{-\alpha^+}\right]\,, &
{\mathcal B} &= -\frac{i\ell}{2}\left(e^{\alpha^+}-e^{\alpha^-}\right)\,,\\
{\mathcal C} &= \frac12\left(e^{\alpha^+}+e^{\alpha^-}\right)\,, &{\mathcal D} &= \frac12\left(\gamma^++\gamma^-\right)-\frac14\left(\beta^+\right)^2e^{-\alpha^+}\,,
\end{align}
\end{subequations}
and for the chemical potentials
\begin{subequations}\label{eq:rule2A}
\begin{align}
\tilde\mu_J &= -\frac{i}{2}\left(\mu_J^++\mu_J^-\right)\,, &
\tilde\mu_H &= -\frac{\ell}{2}\left(\mu_J^+-\mu_J^-\right)\,,\\
\tilde\mu_S &= -\frac{i}{2}\left(\mu_S^++\mu_S^-\right)\,, &
\tilde\mu_M &= -\frac{\ell}{2}\left(\mu_S^+-\mu_S^-\right)\,,
\end{align}
\end{subequations}

By making use of the matrix representation in Appendix \ref{app:MatrixRepsNHs}, the thermal holonomy condition \eqref{eq:Holonomy} implies that
\begin{subequations}
\begin{align}
\tilde\mu_J &= \frac{2\pi n\ell^2\mathcal C}{\mathcal B^2+\ell^2\mathcal C^2}\,,\qquad
\tilde\mu_H = -\frac{2\pi n\ell^2\mathcal B}{\mathcal B^2+\ell^2\mathcal C^2 }\,,\\
\tilde\mu_S &= 2\pi n\ell^2\left[\frac{\left(\mathcal B^2-\ell^2\mathcal C^2\right)\mathcal D-2\mathcal A\mathcal B\mathcal C}{\left(\mathcal B^2+\ell^2\mathcal C^2\right)^2}\right]\,, \\
\tilde\mu_M &= 2\pi n\ell^2\left[\frac{\left(\mathcal B^2-\ell^2\mathcal C^2\right)\mathcal A+2\ell^2\mathcal B \mathcal C\mathcal D}{\left(\mathcal B^2+\ell^2\mathcal C^2\right)^2}\right]\,. \label{eq:17}
\end{align}
\end{subequations}
where $n$ is an arbitrary integer. The entropy of the Euclidean configuration is then given by
\begin{equation}
S=\pi n k \mathcal{A}\,,
\end{equation}
which fully agrees with the expression obtained in the complex $\mathfrak{nw}$ basis in \eqref{eq:Sfrombbulk}.\newline

Trivial holonomy around the angular cycle implies that
\begin{equation}
\mathcal C=\frac12\left(m+n\right),\qquad
\mathcal B=-\frac{i\ell}{2}\left(m-n\right),\qquad
{\mathcal A}={\mathcal D}=0\,,
\end{equation}
which in terms of the Euclidean global charges
\begin{equation}
\begin{aligned}
\mathcal{E}_E&=k\ell\left( {\mathcal{C}}{\mathcal{D}}-\frac{1}{\ell^2}{\mathcal{A}}{\mathcal{B}}\right)\,,&
\mathcal{L}_E&=-k\left({\mathcal{A}}{\mathcal{C}}+\mathcal{B}{\mathcal{D}}\right)\,,\\
\mathcal{M}_E&=\frac{k}{2}\left({\mathcal{C}}^2-\frac{1}{\ell^2}{\mathcal{B}}^2\right)\,,&
\mathcal{S}_E&=-k{\mathcal{B}}{\mathcal{C}}
\end{aligned}
\end{equation}
read
\begin{equation}
\mathcal{E}_E=\mathcal{L}_E=0\,,\qquad
\mathcal{M}_E=\frac{k}{4}\left(m^2+n^2\right)\,,\quad
\mathcal{S}_E=\frac{ik\ell}{4}\left(m^2-n^2\right)\,.
\end{equation}
Thus, configurations with trivial angular holonomy have vanishing entropy.

\section{Matrix representation for $\mathfrak{nw}$} \label{app:MatrixRepNW}
In this appendix, we bring the complex $4\times 4$ matrix representation 
\begin{align}
    \hat{\jmath}&=
    \begin{pmatrix}
    0&0&0&0\\
    0&0&0&-1\\
    0&0&0&0\\
    0&1&0&0
    \end{pmatrix}\,, &&
    \hat{g}_{1}=
    \begin{pmatrix}
    0&-i&0&0\\
    0&0&0&0\\
    0&0&0&0\\
    0&0&i&0
    \end{pmatrix}\,,\\
    &&& \nonumber\\
    \hat{g}_{2}&=
    \begin{pmatrix}
    0&0&0&-i\\
    0&0&-i&0\\
    0&0&0&0\\
    0&0&0&0
    \end{pmatrix}\,,&&
    \hat{s}=
    \begin{pmatrix}
    0&0&-2&0\\
    0&0&0&0\\
    0&0&0&0\\
    0&0&0&0
    \end{pmatrix}\,.
\end{align}
for the Nappi-Witten algebra
\begin{equation}
[\hat{\jmath},\hat{g}_a]=\epsilon_{ab}\hat{g}_b\,,\quad [\hat{g}_a,\hat{g}_b]=\epsilon_{ab}\hat{s}\,.
\end{equation}

\section{Matrix representations for $\mathfrak{nh}_{\pm}$} \label{app:MatrixRepsNHs}

Here, we show useful $8\times 8$ matrix representations for the doubly extended Newton-Hooke algebras on AdS$_3$ and dS$_3$, namely, $\mathfrak{nh}_{-}$ and $\mathfrak{nh}_+$, respectively. For the $\mathfrak{nh}_-$ generators, we have

\begin{equation}
J=\begin{pmatrix}
0&0&0&0&0&0&0&0\\
0&0&-1&0&0&0&0&0\\
0&1&0&0&0&0&0&0\\
0&0&0&0&0&0&0&0\\
0&0&0&0&0&0&0&0\\
0&0&0&0&0&0&-1&0\\
0&0&0&0&0&1&0&0\\
0&0&0&0&0&0&0&0
\end{pmatrix}\,,\qquad
H=\frac{1}{\ell}\begin{pmatrix}
0&0&0&0&0&0&0&0\\
0&0&-1&0&0&0&0&0\\
0&1&0&0&0&0&0&0\\
0&0&0&0&0&0&0&0\\
0&0&0&0&0&0&0&0\\
0&0&0&0&0&0&1&0\\
0&0&0&0&0&-1&0&0\\
0&0&0&0&0&0&0&0
\end{pmatrix}\,,
\end{equation}

\begin{equation}
G_1=\begin{pmatrix}
0&1&0&0&0&0&0&0\\
0&0&0&0&0&0&0&0\\
0&0&0&-\tfrac12&0&0&0&0\\
0&0&0&0&0&0&0&0\\
0&0&0&0&0&1&0&0\\
0&0&0&0&0&0&0&0\\
0&0&0&0&0&0&0&-\tfrac12\\
0&0&0&0&0&0&0&0
\end{pmatrix}\,,\qquad
P_1=\frac{1}{\ell}\begin{pmatrix}
0&1&0&0&0&0&0&0\\
0&0&0&0&0&0&0&0\\
0&0&0&-\tfrac12&0&0&0&0\\
0&0&0&0&0&0&0&0\\
0&0&0&0&0&-1&0&0\\
0&0&0&0&0&0&0&0\\
0&0&0&0&0&0&0&\tfrac12\\
0&0&0&0&0&0&0&0
\end{pmatrix}\,,
\end{equation}

\begin{equation}
G_2=\begin{pmatrix}
0&0&1&0&0&0&0&0\\
0&0&0&\tfrac12&0&0&0&0\\
0&0&0&0&0&0&0&0\\
0&0&0&0&0&0&0&0\\
0&0&0&0&0&0&1&0\\
0&0&0&0&0&0&0&\tfrac12\\
0&0&0&0&0&0&0&0\\
0&0&0&0&0&0&0&0
\end{pmatrix}\,,\qquad
P_2=\frac{1}{\ell}\begin{pmatrix}
0&0&1&0&0&0&0&0\\
0&0&0&\tfrac12&0&0&0&0\\
0&0&0&0&0&0&0&0\\
0&0&0&0&0&0&0&0\\
0&0&0&0&0&0&-1&0\\
0&0&0&0&0&0&0&-\tfrac12\\
0&0&0&0&0&0&0&0\\
0&0&0&0&0&0&0&0
\end{pmatrix}\,,
\end{equation}

\begin{equation}
S=\begin{pmatrix}
0&0&0&-1&0&0&0&0\\
0&0&0&0&0&0&0&0\\
0&0&0&0&0&0&0&0\\
0&0&0&0&0&0&0&0\\
0&0&0&0&0&0&0&-1\\
0&0&0&0&0&0&0&0\\
0&0&0&0&0&0&0&0\\
0&0&0&0&0&0&0&0
\end{pmatrix}\,,\qquad
M=\frac{1}{\ell}\begin{pmatrix}
0&0&0&-1&0&0&0&0\\
0&0&0&0&0&0&0&0\\
0&0&0&0&0&0&0&0\\
0&0&0&0&0&0&0&0\\
0&0&0&0&0&0&0&1\\
0&0&0&0&0&0&0&0\\
0&0&0&0&0&0&0&0\\
0&0&0&0&0&0&0&0
\end{pmatrix}\,.
\end{equation}

While for the $\mathfrak{nh}_+$ generators, the representation is given by
\begin{equation}
\tilde J=\begin{pmatrix}
0&0&0&0&0&0&0&0\\
0&0&-1&0&0&0&0&0\\
0&1&0&0&0&0&0&0\\
0&0&0&0&0&0&0&0\\
0&0&0&0&0&0&0&0\\
0&0&0&0&0&0&-1&0\\
0&0&0&0&0&1&0&0\\
0&0&0&0&0&0&0&0
\end{pmatrix}\,,\qquad
\tilde H=\frac{i}{\ell}\begin{pmatrix}
0&0&0&0&0&0&0&0\\
0&0&-1&0&0&0&0&0\\
0&1&0&0&0&0&0&0\\
0&0&0&0&0&0&0&0\\
0&0&0&0&0&0&0&0\\
0&0&0&0&0&0&1&0\\
0&0&0&0&0&-1&0&0\\
0&0&0&0&0&0&0&0
\end{pmatrix}\,,
\end{equation}

\begin{equation}
\tilde G_1=-i\begin{pmatrix}
0&1&0&0&0&0&0&0\\
0&0&0&0&0&0&0&0\\
0&0&0&-\tfrac12&0&0&0&0\\
0&0&0&0&0&0&0&0\\
0&0&0&0&0&1&0&0\\
0&0&0&0&0&0&0&0\\
0&0&0&0&0&0&0&-\tfrac12\\
0&0&0&0&0&0&0&0
\end{pmatrix}\,,\qquad
\tilde P_1=\frac{1}{\ell}\begin{pmatrix}
0&1&0&0&0&0&0&0\\
0&0&0&0&0&0&0&0\\
0&0&0&-\tfrac12&0&0&0&0\\
0&0&0&0&0&0&0&0\\
0&0&0&0&0&-1&0&0\\
0&0&0&0&0&0&0&0\\
0&0&0&0&0&0&0&\tfrac12\\
0&0&0&0&0&0&0&0
\end{pmatrix}\,,
\end{equation}

\begin{equation}
\tilde G_2=-i\begin{pmatrix}
0&0&1&0&0&0&0&0\\
0&0&0&\tfrac12&0&0&0&0\\
0&0&0&0&0&0&0&0\\
0&0&0&0&0&0&0&0\\
0&0&0&0&0&0&1&0\\
0&0&0&0&0&0&0&\tfrac12\\
0&0&0&0&0&0&0&0\\
0&0&0&0&0&0&0&0
\end{pmatrix}\,,\qquad
\tilde P_2=\frac{1}{\ell}\begin{pmatrix}
0&0&1&0&0&0&0&0\\
0&0&0&\tfrac12&0&0&0&0\\
0&0&0&0&0&0&0&0\\
0&0&0&0&0&0&0&0\\
0&0&0&0&0&0&-1&0\\
0&0&0&0&0&0&0&-\tfrac12\\
0&0&0&0&0&0&0&0\\
0&0&0&0&0&0&0&0
\end{pmatrix}\,,
\end{equation}

\begin{equation}
\tilde S=\begin{pmatrix}
0&0&0&-1&0&0&0&0\\
0&0&0&0&0&0&0&0\\
0&0&0&0&0&0&0&0\\
0&0&0&0&0&0&0&0\\
0&0&0&0&0&0&0&-1\\
0&0&0&0&0&0&0&0\\
0&0&0&0&0&0&0&0\\
0&0&0&0&0&0&0&0
\end{pmatrix}\,,\qquad
\tilde M=\frac{i}{\ell}\begin{pmatrix}
0&0&0&-1&0&0&0&0\\
0&0&0&0&0&0&0&0\\
0&0&0&0&0&0&0&0\\
0&0&0&0&0&0&0&0\\
0&0&0&0&0&0&0&1\\
0&0&0&0&0&0&0&0\\
0&0&0&0&0&0&0&0\\
0&0&0&0&0&0&0&0
\end{pmatrix}\,.
\end{equation}

 \bibliographystyle{JHEP}
 \bibliography{biblio.bib}

\end{document}